\RequirePackage[T1]{fontenc}
\documentclass[fleqn]{2023SCGE}
\usepackage{microtype}
\usepackage{amsmath}

\usepackage{aas_macros}

\usepackage{amssymb,amsmath}
\usepackage{xspace}
\usepackage{multirow,array}
\usepackage[percent]{overpic}

\usepackage{enumitem}
\usepackage{xcolor}

\graphicspath{{./}{Figures/}}

\usepackage{xcolor}

\newcommand{\ud}{\mathrm{d}}
\newcommand{\msunh}{h^{-1}\mathrm{M}_\odot }
\newcommand{\mpch}{h^{-1}\mathrm{Mpc} }
\newcommand{\kmpch}{h\mathrm{Mpc}^{-1} }
\newcommand{\Rid}{R_{\rm id}}
\newcommand{\Rvir}{R_{\rm vir}}
\newcommand{\Mvir}{M_{\rm vir}}

\begin{document}
\ensubject{subject}

\ArticleType{Article}
\SpecialTopic{SPECIAL TOPIC: }
\Year{2026}
\Month{December}
\Vol{66}
\No{1}
\DOI{??}
\ArtNo{000000}
\ReceiveDate{--}
\AcceptDate{--}

\title{HEDRA II: accurate predictions of halo and matter clustering across redshifts and cosmologies based on a physical halo model}{HEDRA II: accurate predictions of halo and matter clustering across redshifts and cosmologies based on a physical halo model}

\author[1,2,3]{Yifeng Zhou}{}
\author[1,2,3]{Jiaxin Han}{{jiaxin.han@sjtu.edu.cn}}
\author[1,2,3]{Zhao Chen}{}
\author[4,5]{Liang Gao}{}
\author[1,2,3]{Swati Gavas}{}
\author[1,2,3,4]{\\Yipeng Jing}{}
\author[1,2,3,4]{Xiaohu Yang}{}
\author[1,2,3]{Yu Yu}{}
\address[1]{Department of Astronomy, School of Physics and Astronomy, Shanghai Jiao Tong University, Shanghai 200240, China}
\address[2]{State Key Laboratory of Dark Matter Physics, School of Physics and Astronomy, Shanghai Jiao Tong University, Shanghai 200240, China}
\address[3]{Key Laboratory for Particle Astrophysics and Cosmology (MOE)/Shanghai Key Laboratory for Particle Physics and Cosmology, Shanghai 200240, China}
\address[4]{Tsung-Dao Lee Institute, Shanghai Jiao Tong University, Shanghai 200240, China}
\address[4]{School of Physics and Astronomy, Beijing Normal University, Beijing 100875, People’s Republic of China}
\address[5]{School of Physics and Microelectronics, Zhengzhou University, Zhengzhou 450001, China}

\AuthorMark{Zhou Y.}

\AuthorCitation{Zhou Y., et al.}

\abstract{
We present HEDRA, a physical Halo modEl based on the Depletion RAdius, designed to accurately predict the matter and halo auto-power spectra and the halo--matter cross-power spectrum across a broad range of $w_0w_a{\rm CDM}+\Sigma m_{\rm \nu}$ cosmologies. By extending the classical halo-model framework, we augment the halo component with two additional components: the unresolved component and the subhalo component. The halo component is implemented using the depletion-radius ($\Rid$) halo properties calibrated in Paper~I \cite{HEDRAI} and makes the dominant contribution at late stages of structure formation. The unresolved component, which captures contributions from less-developed structures, is modeled using linear theory and one-loop perturbation theory and dominates the matter power spectrum at high redshifts. The subhalo term, which accounts for small-scale substructures, mainly contributes to the power on scales $k>1\,h\,\mathrm{Mpc}^{-1}$. Combining these three components, HEDRA achieves an RMS error of $2.40\%$ for the matter power spectrum $P_{\rm mm}$ against the KUN simulation suite over $z=0-3$ and $k=10^{-2}-10^{1}\,h\,\mathrm{Mpc}^{-1}$. The halo--matter power spectrum $P_{\rm hm}$ and the halo auto-power spectrum $P_{\rm hh}$ can also be reproduced within the unified HEDRA framework. Over the same range of cosmological parameters and for $k<3\kmpch$, HEDRA achieves $\sim10\%$ accuracy for $P_{\rm hm}$ at $z\leq3$ and for $P_{\rm hh}$ at $z\leq1$. This versatility makes HEDRA well suited to future multi-observable analyses. Compared with other variants of the halo model that rely on ad hoc fine-tuning, HEDRA is built directly on halo properties calibrated using simulations 
and can be naturally extended to other tracers. The HEDRA code is publicly available at \url{https://github.com/Primaryseed/HEDRA} }

\keywords{
cosmology, large scale structure of the Universe, computer modeling and simulation}

\PACS{98.80.-k, 98.65.Dx, 95.35.+d, 95.75.Pq}

\maketitle

\begin{multicols}{2}

\section{Introduction}
Theoretical understanding of the structure formation process is a central task of modern cosmology. While perturbation theory can describe the evolution of the density field at early times and on large scales (e.g., \cite{Bernardeau2002SPT,Buchert1992LPT}), its accuracy deteriorates as gravitational clustering becomes strongly nonlinear. The most accurate predictions for nonlinear structure formation currently come from $N$-body simulations (e.g., \cite{Springel2005Simulation,Jiutian}). However, their computational cost makes it impractical to cover the full range of scales, resolutions, and cosmological parameters required for precision cosmology. Emulators offer an efficient alternative by interpolating predictions from a finite set of simulations across cosmological parameter space (e.g., \cite{Heitmann2014CosmicEmu,Lawrence2017MiraTitan,Zhai2018Aemulus,BACCO1,EuclidEmu2021,MiraEmu2023,Chen2025Semulator1}). Although highly accurate within their calibrated domain, they provide less direct physical insight than analytic models, and their reliability when extrapolated beyond this domain is less certain.

The halo model provides a powerful complementary framework that bridges perturbation theory and numerical simulations (see \cite{cooray2002halomodel,Asgari23halomodel}, for reviews). By treating the cosmic density field as a superposition of discrete dark matter halos, each characterized by a density profile and spatial distribution, the halo model decomposes the matter power spectrum into physically interpretable contributions. The large-scale clustering of halos is described by perturbation theory and linear bias, while the small-scale structure within individual halos is calibrated from simulations. This decomposition yields an analytic prescription for computing the nonlinear power spectrum that is computationally fast, physically intuitive, and extends naturally to predictions beyond the power spectrum itself, including higher-order statistics \cite{Ma2000HighOrder,Takada2003HighOrder} and observables involving baryonic tracers \cite{Seljak2000HM_galaxy,Komatsu2002HMtSZ,Padmanabhan2017HMHI}.

Despite its conceptual appeal, the vanilla halo model is well known to suffer from systematic inaccuracies, particularly in the transition region between the one-halo and two-halo terms~\cite{Mead2020HMCODE}, typically for $k \sim 0.1$--$1\,h\,{\rm Mpc}^{-1}$. This deficiency reflects a tension between the idealized assumptions of the model and the complex reality of halo formation. In particular, the standard implementation assumes that all matter resides in halos and truncates halo profiles at a spherical-overdensity boundary motivated by spherical collapse~\cite{Gunn1972SCmodel}. In practice, halos are continuously growing structures whose extended envelopes contribute to matter clustering beyond the nominal virial radius. Truncating their profiles at this radius therefore contributes to systematic errors in the transition region.

One approach is to introduce empirical modifications to the standard halo-model prescription to improve agreement with simulations. Examples include HALOFIT \cite{Smith2003HALOFIT,Takahashi2012HALOFIT} and HMCODE \cite{Mead2015HMCODE,Mead2016HMCODE,Mead2020HMCODE}, which adjust the transition between regimes and incorporate additional cosmology-dependent parameters. While these models achieve high accuracy, their fitted ingredients may not correspond directly to halo properties measured in simulations, making their physical interpretation less transparent. Beyond these empirical modifications, other approaches include introducing compensated density profiles to enforce local mass conservation \cite{ADM1,ADM2}, incorporating the cosmic-web environment into the halo clustering prescription \cite{WHM}, and combining the halo model with effective field theory techniques \cite{EHM}.

A complementary approach is to reconsider the halo definition and calibrate the corresponding model ingredients. Recent works have revealed that a dark matter halo is intrinsically a stratified structure characterized by multiple boundaries (see \cite{Han2026boundaries}, for a review). In particular, the growing halo envelope extends well beyond the virial radius and contributes to the matter distribution on inter-halo scales (e.g., \cite{DiemerDynamical1,Garcia3,DynamicalHM24Salazar}). Among these, the depletion radius~\cite{Fong2021depletionradius} has been found to be particularly suitable for the halo model. Defined as the radius at which the mass inflow rate reaches its maximum, the depletion radius marks the physical transition between a growing halo and the surrounding supporting environment~\cite{Gao2023depletionradius}. Statistical studies have also found that it closely matches the optimal exclusion radius in halo-model calculations~\cite{Garcia2,Fong2021depletionradius}. Y. Zhou and J. Han~\cite{Zhou2026accretion} have shown that the ratio of depletion radius to virial radius depends strongly on the mass accretion rate, establishing a close connection between this boundary and halo growth history. From an observational perspective, the depletion radius can in principle be probed through the kinematics of satellite galaxies \cite{Li2021depletion} and weak gravitational lensing measurements \cite{Fong2022depletion}, opening possibilities for applying this boundary definition to observational studies of halo structure.

By constructing a halo catalog based on the depletion radius and calibrating halo properties according to this boundary definition, Y. Zhou and J. Han~\cite{Zhou&Han23,Zhou&Han25} demonstrated that the halo model can achieve significantly improved accuracy in the transition region without requiring ad hoc corrections. These studies, however, were restricted to a single cosmology at redshift $z=0$. To construct a halo model applicable to precision cosmology, it is essential to extend the framework across the full range of cosmologies and redshifts relevant for ongoing and future surveys. This generalization constitutes the primary goal of the present work and defines the scope of the \textbf{H}alo mod\textbf{E}l based on the \textbf{D}epletion \textbf{RA}dius (\textbf{HEDRA}) project. Paper~I \cite{HEDRAI} of \textbf{HEDRA} develops the depletion-radius halo catalog across a wide range of cosmologies and redshifts, characterizes the universality of halo demographics including the halo mass function and halo bias, and establishes the self-consistent analysis framework required to interpret these statistics. The present paper proceeds to construct the complete halo model based on the depletion radius, validates its predictions for the matter, halo-matter, and halo-halo power spectra against numerical simulations.

This paper is organized as follows. Section~\ref{sec:simulation} introduces the simulations and halo catalog. Section~\ref{sec:framework} reviews the standard halo-model framework and its limitations. Section~\ref{sec:HEDRA_framework} presents the improved framework and the ingredients adopted in HEDRA. Section~\ref{sec:results} compares its predictions for the matter--matter, halo--matter, and halo--halo power spectra with the KUN simulations. Section~\ref{sec:discussion} examines predictions beyond the KUN parameter space and discusses sources of systematic error and remaining theoretical limitations. We summarize our conclusions in Section~\ref{sec:summary}.

\section{Simulation Data}
\label{sec:simulation}
In this work, we use the KUN simulation suite~\cite{Chen2025CSSTemu1}, a subset of the Jiutian simulation suite~\cite{Jiutian}. The KUN suite comprises 129 simulations, each with a box size of $L=1h^{-1}{\rm Gpc}$ and $3072^3$ particles, corresponding to a particle mass of $m_{\rm p}=2.87(\Omega_{\rm cb}/0.3)\times10^9\msunh$. The suite includes a fiducial Planck 2018 cosmology (c0000) and 128 additional cosmologies (c0001--c0128) sampled using a Sobol sequence over the following eight-dimensional parameter space:
\begin{equation}
\begin{aligned}
\Omega_{\mathrm{b}} & \in[0.04, 0.06]\ , \\
\Omega_{\mathrm{cb}} & \in[0.24, 0.40]\ , \\
n_{\mathrm{s}} & \in[0.92, 1.00]\ , \\
H_0 & \in[60, 80]\ \mathrm{km\, s^{-1}\, Mpc^{-1}}\ , \\
A_{s} & \in[1.70, 2.50] \times 10^{-9}\ , \\
w_{0} & \in[-1.30, -0.70]\ , \\
w_{a} & \in[-0.50, 0.50]\ , \\
\sum m_{\nu} & \in [0.00, 0.30]\ \mathrm{eV}\ .
\label{eq:parameter_range}
\end{aligned}
\end{equation}
Here, $\Omega_{\rm b}$ and $\Omega_{\rm cb}$ denote the present-day density parameters of baryons and of the combined cold dark matter plus baryon (hereafter, cold matter) component, respectively. The primordial power spectrum is specified by its spectral index $n_{\rm s}$ and amplitude $A_{\rm s}$, while $H_0$ denotes the present-day Hubble parameter. The evolution of dark energy is described by the CPL parameterization~\cite{CPL1,CPL2}, $w=w_0+(1-a)w_a$, and $\sum m_{\nu}$ denotes the total mass of massive neutrinos. The simulations evolve only the cold matter particles, with the effects of massive neutrinos on the cold matter component incorporated through the Newtonian motion gauge method~\cite{neutrinos1,neutrinos2}. Unless otherwise stated, references to ``matter'' throughout this paper, including its density, overdensity, power spectra, and linear variance, refer to the cold matter component.

Halo candidates identified with \textsc{ROCKSTAR}~\cite{Behroozi2013rockstar} constitute the original host-halo catalog (hereafter, \textsc{ROCKSTAR}-catalog). Their masses and radii are defined using the virial-overdensity criterion motivated by the spherical-collapse model~\cite{Bryan1998virialdefinition}. The overdensity within the virial radius $\Rvir$ is given by
\begin{equation}
    \Delta_{\rm vir}(z) \equiv \frac{\rho_{\rm vir}(z)}{\rho_{\rm crit}(z)}
    =18\pi^2+82x-39x^2,
    \label{eq:virial_densityratio}
\end{equation}
where $x=\Omega_{\rm cb}(z)-1$. The mass enclosed within $\Rvir$ is defined as the virial mass $\Mvir$.

In this work, we focus on a more physically motivated halo boundary, the depletion radius $\Rid$~\cite{Fong2021depletionradius,Gao2023depletionradius}, identified as the radius where the mass inflow rate reaches its maximum. Y. Zhou and J. Han~\cite{Zhou2026accretion} show that the depletion radius depends strongly on the recent mass accretion rate while maintaining an approximate scaling relation $\Rid\approx2\Rvir$ with the virial radius. To construct a depletion-radius halo catalog (hereafter, $\Rid$-catalog), we impose a hard-sphere exclusion criterion of $\Rid$ on the original \textsc{Rockstar}-catalog. For each pair of halos with overlapping depletion regions, we retain the more massive halo and remove the less massive one. This procedure retains isolated halos with well-defined depletion regions.

The resulting $R_{\rm id}$-catalog is statistically distinct from the original \textsc{ROCKSTAR}-catalog and therefore requires its own calibration of halo properties. Paper~I \cite{HEDRAI} established these calibrations using the KUN simulations and found approximately universal behavior across cosmologies and redshifts. We adopt these results as the ingredients of HEDRA, as summarized in Section~\ref{sec:ingredients}.

\section{Halo model framework}
\label{sec:framework}

\subsection{Overview of the vanilla halo model}
We first review the vanilla halo model to establish the notation and identify the assumptions revisited in our improved framework.

The halo model describes the continuous matter distribution as a superposition of halos, specified by their positions and internal density profiles. For a halo of mass $m$ centered at $\mathbf{x}_i$, we denote its density profile by $\rho_{\rm h}(\mathbf{x}-\mathbf{x}_i|m)$, normalized such that
\begin{equation}
    m=\int \rho_{\rm h}(\mathbf{x}|m)\,\ud^3\mathbf{x}.
\end{equation}
We denote the number density field per unit halo mass at mass $m$ by $n(\mathbf{x}|m)$.
\begin{equation}
    n(\mathbf{x}|m) = \sum_i \delta^{\rm D}(\mathbf{x}-\mathbf{x}_i|m),
    \label{eq:halo_number_density}
\end{equation}
and the corresponding halo overdensity is defined as
\begin{equation}
    \delta_{\rm h}(\mathbf{x}|m)
    = \frac{n(\mathbf{x}|m)}{\bar{n}(m)}-1
    = \frac{\sum_i \delta^{\rm D}(\mathbf{x}-\mathbf{x}_i|m)}
    {\left\langle \sum_i \delta^{\rm D}(\mathbf{x}-\mathbf{x}_i|m) \right\rangle}-1,
    \label{eq:halo_overdensity}
\end{equation}
where $\bar n(m)\equiv \ud N/(\ud V\,\ud m)$ is the differential halo mass function.

The vanilla halo model starts from a simple assumption that all mass is contained within halos of various masses. This implies that the local matter density, $\rho(\mathbf{x})$, can be written as a sum over all halos
\begin{align}
    \rho(\mathbf{x}) &= \sum_i \rho_{\rm h}(\mathbf{x}-\mathbf{x}_i|m_i) \nonumber\\
    &= \int\rho_{\rm h}(\mathbf{x}-\mathbf{x}'|m)n(\mathbf{x'}|m)\ud m \ud^3\mathbf{x}',
\end{align}
and the mean matter density receives contributions from halos of all masses
\begin{equation}
    \bar{\rho} = \langle\rho(\mathbf{x})\rangle= \int\bar{n}(m)m\ud m.
\end{equation}
Furthermore, the vanilla halo model assumes that halo masses range from $0$ to infinity. Therefore, the matter overdensity can be written as
\begin{align}
    \delta_{\rm m}(\mathbf{x}) &= \rho(\mathbf{x})/\bar{\rho}-1 \nonumber\\
    &=\int\frac{\rho_{\rm h}(\mathbf{x}-\mathbf{x}'|m)}{\bar{\rho}}[n(\mathbf{x}'|m)-\bar{n}(m)]\ud m\ud^3\mathbf{x}' \nonumber\\
    &=\int\bar{n}(m)\frac{\rho_{\rm h}(\mathbf{x}-\mathbf{x}'|m)}{\bar{\rho}}\delta_{\rm h}(\mathbf{x}'|m)\ud m\ud^3\mathbf{x}'.
    \label{eq:matter_overdensity}
\end{align}
This equation indicates that the matter field is the convolution of the halo overdensity field with the internal density profiles.

It is more convenient to treat the convolution in Fourier space. We define the Fourier transform and its inverse via the following convention
\begin{align}
    A(\mathbf{k}) &= \int B(\mathbf{x}){\rm e}^{-{\rm i}\mathbf{k}\cdot\mathbf{x}}\ud^3\mathbf{x}; \\
    B(\mathbf{x}) &= \frac{1}{(2\pi)^3}\int A(\mathbf{k}){\rm e}^{{\rm i}\mathbf{k}\cdot\mathbf{x}}\ud^3\mathbf{k}.
\end{align}
Taking the Fourier transform of Equation~\ref{eq:matter_overdensity} and exploiting statistical isotropy, we have
\begin{equation}
    \delta_{\rm m}(k)=\int\bar{n}(m) \frac{U(k|m)}{\bar{\rho}}\delta_{\rm h}(k|m)\ud m
\end{equation}
where $U(k|m)$ is the $k$-space halo profile corresponding to $\rho_{\rm h}(r|m)$, with the large-scale limit $U(k\rightarrow0|m)=m$. In the vanilla halo model, it is convenient to assume that halos trace the underlying matter field with a linear bias, i.e., $\delta_{\rm h}(\mathbf{x}|m)\approx b(m)\delta_{\rm m}(\mathbf{x})$. Therefore, the local mass conservation relation
\begin{equation}
    1=\int\bar{n}(m)\frac{m}{\bar{\rho}}b(m)\ud m
    \label{eq:local_mass_conservation}
\end{equation}
should be satisfied on large scales.

With the halo and matter overdensities obtained above, various two-point statistics can be derived. Under the linear approximation, the halo-halo power spectrum can be expressed in terms of the linear halo bias $b(m)$ and the linear matter power spectrum $P_{\rm L}(k)$ as
\begin{align}
    P_{\rm hh}(k|m,m') &= P^{\rm 1h}_{\rm hh}(k|m,m')+P^{\rm 2h}_{\rm hh}(k|m,m'),\nonumber\\
    P^{\rm 1h}_{\rm hh}(k|m,m')
    &=\frac{\delta^{\rm D}(m-m')}{\bar n(m)},\nonumber\\
    P^{\rm 2h}_{\rm hh}(k|m,m')&=b(m)b(m')P_{\rm L}(k),
    \label{eq:Phh}
\end{align}
where $\delta^{\rm D}(m-m')$ is the Dirac delta in halo mass. The first term arises from halo self-pairs and represents shot noise, while the second describes correlations between distinct halos.

Combining Equations~\ref{eq:halo_overdensity} and \ref{eq:matter_overdensity}, the halo-matter power spectrum is expressed as
\begin{align}
    P_{\rm hm}(k|m) &= P^{\rm 1h}_{\rm hm}(k|m)+P^{\rm 2h}_{\rm hm}(k|m) \nonumber \\
    P^{\rm 1h}_{\rm hm}(k|m)&=\frac{U(k|m)}{\bar{\rho}} \nonumber \\
    P^{\rm 2h}_{\rm hm}(k|m)&=\int \bar{n}(m')\frac{U(k|m')}{\bar{\rho}}P^{\rm 2h}_{\rm hh}(k|m,m')\ud m'.
    \label{eq:vhm_Phm}
\end{align}
The one-halo term $P^{\rm 1h}_{\rm hm}$ is simply the $k$-space halo profile $U(k|m)$ normalized by the mean matter density, arising from the shot-noise term of $P_{\rm hh}$. The two-halo term $P^{\rm 2h}_{\rm hm}$ is a convolution of the halo profile with the spatial distribution of halos, weighted by the halo number density.

Using Equation~\ref{eq:matter_overdensity}, the matter-matter power spectrum can be written as 
\begin{align}
    P_{\rm mm}(k) &= P^{\rm 1h}_{\rm mm}(k) + P^{\rm 2h}_{\rm mm}(k) \nonumber\\
    P_{\rm mm}^{\rm 1h}(k)&=\int \bar{n}(m)\frac{U^2(k|m)}{\bar{\rho}^2}\ud m \nonumber\\
    P_{\rm mm}^{\rm 2h}(k)&= \int \bar{n}(m)\frac{U(k|m)}{\bar{\rho}}\ud m \nonumber\\
    &\times \int \bar{n}(m')\frac{U(k|m')}{\bar{\rho}}P^{\rm 2h}_{\rm hh}(k|m,m')\ud m'
    \label{eq:vhm_Pmm}
\end{align}
Again, the former and the latter are the one-halo and two-halo terms, respectively.

To implement the halo model, one must specify three basic ingredients: the halo density profile $\rho_{\rm h}(r|m)$, the halo mass function $\bar{n}(m)$, and the halo bias $b(m)$. In the conventional recipe, halos are identified using a spherical-overdensity criterion. Therefore, a halo is treated as a virialized object of mass $M_{\rm vir}$ that occupies a spherical region of radius $R_{\rm vir}$, within which the mean enclosed density reaches the virial threshold. The internal structure of a halo is commonly described by the NFW profile
\begin{equation}
    \rho_{\rm h}(r) = \frac{\rho_{\rm s}}{(r/r_{\rm s})(1+r/r_{\rm s})^2},
\end{equation}
where $r_{\rm s}$ and $\rho_{\rm s}$ are the scale radius and scale density. In practice, the profile is truncated at $R_{\rm vir}$, both to remain consistent with the spherical-collapse picture and to avoid the divergent mass at large radii.

The halo mass function can be calibrated directly from numerical simulations, and it has been found to take an approximately universal form in terms of a multiplicity function $f(\nu)$,
\begin{equation}
    \frac{m}{\bar{\rho}}\bar{n}(m)\ud m = f(\nu)\frac{\ud\nu}{\nu}
    \label{eq:num_to_fnu}
\end{equation}
where $\nu=\delta_{\rm c}/\sigma(m)$ is the peak height, $\delta_{\rm c}\approx1.686$ is the spherical-collapse threshold, and $\sigma(m)$ is the rms fluctuation of the linear density field smoothed on the Lagrangian scale enclosing mass $m$. The analytic form of $f(\nu)$ was first introduced by W. H. Press and P. Schechter~\cite{Press1974}, and later rederived and extended by J. R. Bond et al.~\cite{Bond1991} within the excursion-set formalism:
\begin{equation}
    f(\nu)=\sqrt{\frac{2}{\pi}}\nu e^{-\nu^2/2}.
    \label{eq:HMF_EPS}
\end{equation}

The halo bias can be derived using the peak--background split \cite
{Mo1996PBS,Sheth2001PBS}. For the halo mass function given by Equation~\ref{eq:HMF_EPS}, the corresponding halo bias is
\begin{align}
    b(m) &= 1-\frac{1}{\delta_{\rm c}}\frac{\ud\ln f(\nu)}{\ud\ln\nu} \nonumber\\
    &= 1+\frac{\nu^2-1}{\delta_{\rm c}}.
\end{align}

With these ingredients specified, the halo model can then be used to compute $P_{\rm hh}$, $P_{\rm hm}$, and $P_{\rm mm}$, introduced above.

\subsection{Limitations of the Vanilla Model}
Although physically intuitive, the vanilla halo model does not generally achieve the accuracy required for precision cosmology, particularly in the transition region between the one- and two-halo regimes. Here, we review four limitations relevant to the improvements developed below.

\subsubsection{Finite resolved mass range}
The halo-model mass integrals formally extend over the full halo-mass range, from zero to infinity. In practice, however, the halo abundance, density profiles, and bias can only be constrained over the finite mass range resolved by the simulation. The high-mass end is usually less problematic, as the halo abundance decreases exponentially with mass. The low-mass end is more challenging: the mass integral converges only slowly toward low masses, while the properties of low-mass halos are poorly constrained by the finite mass resolution. Therefore, extrapolating these properties to lower masses is potentially risky in halo-model computations.

For a fixed simulation mass resolution, the fraction of matter contained in halos above the resolution limit decreases with increasing redshift. Consequently, the contribution from matter outside the resolved mass range becomes increasingly important at higher redshift. This clustering contribution must be treated carefully in power-spectrum predictions when comparing with numerical simulations.

\subsubsection{Contribution from substructure}
Most analytical implementations of the halo model describe halos using smooth, spherically symmetric density profiles. In reality, substructure enhances matter clustering on scales smaller than the typical halo size, contributing additional power to the matter power spectrum. Although neglecting substructure simplifies the model, this approximation can limit its accuracy on the small scales probed by high-resolution simulations and precision observations.

The contribution from substructure can, however, be obscured by uncertainties in other model ingredients. At $k>1\kmpch$, halo-model predictions are sensitive to halo concentrations, the halo mass function, the adopted halo boundary, and the mass-integration range. Depending on specific choices, the predicted power spectrum may either underestimate or overestimate the simulation results, making it difficult to isolate the effect of missing substructure.

\subsubsection{Halo-halo correlation in the quasi-linear regime}
The linear approximation for the halo--halo correlation function is widely used, but it is known to suffer from systematic shortcomings across scales. On quasi-linear scales, approximately $r\sim1-10\,\mpch$, the measured halo--halo correlation function deviates from the linear prediction because of non-linear evolution. At smaller scales, the correlation function is suppressed below a characteristic scale due to halo exclusion.

Previous studies have attributed the quasi-linear discrepancy to beyond-linear bias, introducing non-linear coefficients~\cite{McDonald2006NLB} or a scale-dependent function~\cite{tinker2005radialbias,Mead2021nonlinearbias} to correct it. Alternatively, Paper~I \cite{HEDRAI} proposed a simpler model, based on the finding that the halo--halo correlation function of $\Rid$-halos exhibits a self-similar power-law behavior that persists across redshifts and cosmologies. This result provides a concise alternative for describing halo--halo correlations in the quasi-linear regime.

Halo exclusion also affects the halo--halo correlation function on small scales. For a halo catalog constructed with a non-overlap criterion, halo pairs are absent below a characteristic separation set by their boundaries. However, the vanilla halo model assumes $\xi_{\rm hh}\approx b_1b_2\xi_{\rm L}$, thereby neglecting halo exclusion. Many studies (e.g., \cite{tinker2005radialbias, Smith2007NLB, Baldauf2013exclusion, Garcia2, Zhou&Han23}) have shown that accounting for halo exclusion significantly affects model accuracy on transition scales. However, an exact treatment of halo exclusion remains challenging, because the definition of the halo boundary is ambiguous.

\subsubsection{Halo boundary and profile}
In the vanilla halo model, halos are defined as spherical-overdensity
halos with a boundary set by the virial radius. The corresponding density
profile is then truncated at this radius. This prescription does not
capture the gradual transition between the halo interior and its
surrounding environment. Accretion and mergers can deposit matter beyond
the virial radius, where this material still contributes to the total matter clustering. Omitting this contribution can therefore lead
to systematic errors in the transition region.

Several studies have proposed alternative descriptions of halo outskirts and their transition to the surrounding matter distribution. Based on the
splashback radius, which is identified from particle dynamics,
B. Diemer~\cite{DiemerDynamical1} developed a fitting function that describes the steepening of the halo density profile associated with splashback. Focusing on
the boundary imprinted on the halo--matter correlation function,
E. Hayashi and S. D. M. White~\cite{Hayashi2008xihm} extended the halo profile beyond the virial radius
and matched it to the linear correlation function, while R. García et al.~\cite{Garcia2}
developed a smooth functional form to describe the transition between the
halo and its surrounding environment. A. Y. Chen and N. Afshordi~\cite{ADM2}, in contrast, derived a
compensated profile that enforces local mass conservation and includes a negative contribution in the outskirts.

\section{Towards an improved halo model}
\label{sec:HEDRA_framework}

\subsection{Improvements on the model framework}
\label{sec:improve_framework}
As discussed in Section~\ref{sec:framework}, halo--halo correlations are a key ingredient of the halo model. We extend the halo--halo correlation function beyond the linear approximation by accounting for non-linear clustering and halo exclusion:
\begin{equation}
	\xi^{\rm 2h}_{\rm hh}(r|m_1,m_2)=\left\{
	\begin{aligned}
		-1 &,& 0 < r \leq R_{\rm ex}\\
		 B_{\rm hh}(m_1,m_2)\hat{\xi}(r)&,& r > R_{\rm ex}
	\end{aligned}
	\right.
	\label{eq:xi_hh_2h}
\end{equation}
where the exclusion scale $R_{\rm ex}=r(m_1)+r(m_2)$ is the sum of the radii of the halo pair with masses $m_1$ and $m_2$. The amplitude $B_{\rm hh}(m_1,m_2)$ and the function $\hat{\xi}(r)$ describe the mass dependence and radial dependence of non-linear clustering. As concluded in Paper~I \cite{HEDRAI}, the reduced halo--halo correlation function exhibits a near-universal form on quasi-linear scales, 
so we can assume that $\hat{\xi}(r)$ is mass-independent. The mass dependence is then absorbed into $B_{\rm hh}(m_1,m_2)$ that includes the non-linear bias contribution $\epsilon(m_1,m_2)$, namely $B_{\rm hh}(m_1,m_2)=b(m_1)b(m_2)+\epsilon(m_1,m_2)$. In principle, $B_{\rm hh}$ is non-separable, meaning that $B_{\rm hh}(m_1,m_2)\neq \sqrt{B_{\rm hh}(m_1,m_1)B_{\rm hh}(m_2,m_2)}$.

Taking the Fourier transform gives the corresponding halo--halo power spectrum:
\begin{align}
    P^{\rm 2h}_{\rm hh}(k|m_1,m_2)=4\pi\int_0^\infty r^2{\rm d}rj_0(kr)\xi^{\rm 2h}_{\rm hh}(r|m_1,m_2)\nonumber\\
    =B_{\rm hh}(m_1,m_2)\hat{P}(k)-P_{\rm hh}^{\rm exc}(k|m_1,m_2),
\label{eq:Phh_exc}
\end{align}
where
\begin{align}
    \hat{P}(k)&=4\pi\int_{0}^{\infty}r^2{\rm d}rj_0(kr)\hat{\xi}(r),\\
    P_{\rm hh}^{\rm exc}&=4\pi\int_0^{R_{\rm ex}}r^2{\rm d}rj_0(kr)[1+B_{\rm hh}(m_1,m_2)\hat{\xi}(r)].
    \label{eq:exclusion_term}
\end{align}
The first term is the halo clustering without exclusion, and the second term is its exclusion correction. 
In what follows we refer to $\hat{\xi}(r)$ and $\hat{P}(k)$ as the unit halo correlation and the unit halo power, respectively. 
The detailed analytical modeling of these two quantities will be presented in Section~\ref{sec:halo_demographics}.

To account for matter outside the resolved halo population, we decompose
the density contrast into a halo contribution and an unresolved
contribution,
\begin{align}
    \delta(k)&= \delta^{\rm halo}(k)+ \delta^{\rm unr}(k),\nonumber\\
    &=\int_{M_{\rm min}}^{M_{\rm max}}\bar{n}(m)\frac{U(k|m)}{\bar{\rho}}\delta_{\rm h}(k|m)\ud m + \delta^{\rm unr}(k) \label{eq:overdensity_improved}
\end{align}
where $\delta^{\rm halo}$ and $\delta^{\rm unr}$ denote the contributions of the halo and unresolved components to the total matter density contrast, respectively. In this work, we set the resolved halo mass range [$M_{\rm min}$,$M_{\rm max}$]=[$10^{11.5},10^{16}$]$\msunh$ to match the mass range over which the halo properties are calibrated. On large scales, the clustering fraction contributed by halos in mass range $[M_{\rm min},M_{\rm max}]$ is
\begin{equation}
    F_{\rm halo} \approx \int_{M_{\rm min}}^{M_{\rm max}}\bar{n}(m)b(m)\frac{m}{\bar{\rho}}\ud m
\end{equation}
The local mass conservation (Equation~\ref{eq:local_mass_conservation}) further implies that the remaining clustering contribution,
\begin{equation}
    F_{\rm unr}=1-F_{\rm halo}=f_{\rm unr}b_{\rm unr},
    \label{eq:unr_fraction}
\end{equation}
requires additional modeling beyond the halo prescription. Here $f_{\rm unr}$ is the mass fraction of the unresolved component defined as
\begin{equation}
    f_{\rm unr} = 1-\int_{M_{\rm min}}^{M_{\rm max}}\bar{n}(m)\frac{m}{\bar{\rho}}\ud m
\end{equation}
and $b_{\rm unr}$ is the effective bias of the unresolved component. 

Using Equations~\ref{eq:Phh_exc} and \ref{eq:overdensity_improved}, the halo--matter power spectrum can be written as
\begin{align}
    P_{\rm hm}(k|m)&= \langle\delta_{\rm h}\delta^{\rm halo}\rangle+\langle\delta_{\rm h}\delta^{\rm unr}\rangle \nonumber\\
    &=P_{\rm hm}^{\rm halo}(k|m)+P_{\rm hm}^{\rm hu}(k|m)
\end{align}
where $P_{\rm hm}^{\rm halo}(k|m)$ and $P_{\rm hm}^{\rm hu}(k|m)$ denote the clustering contributions from the halo component and the halo--unresolved cross-correlation, respectively. The halo component is still decomposed into the one- and two-halo terms
\begin{align}
    \label{eq:hm_1h}
    P_{\rm hm}^{\rm 1h}(k|m) &= \frac{U(k|m)}{\bar{\rho}}, \\
    P_{\rm hm}^{\rm 2h}(k|m) &= \int_{M_{\rm min}}^{M_{\rm max}}\ud m' \bar{n}(m')\frac{U(k|m')}{\bar{\rho}}\nonumber\\
    &\times [b(m)b(m')\hat{P}(k)-P_{\rm hh}^{\rm exc}(k|m,m')].
    \label{eq:hm_2h}
\end{align}
Here we use the product of the linear biases, $b(m)b(m')$, rather than the full amplitude $B_{\rm hh}(m,m')$. This choice is consistent with the definitions of $F_{\rm halo}$ and $F_{\rm unr}$ above. In this prescription, the contribution associated with the beyond-linear term $\epsilon(m,m')$ is absorbed into the effective unresolved contribution.

We assume that the distribution of the unresolved component around halo centers is described by a scale-dependent function $\hat{P}^{\rm hu}(k)$ multiplied by a mass-dependent amplitude $b_{\rm unr}b(m)$.  Within the halo boundary $R=R(m)$, the unresolved component is suppressed due to halo exclusion. The resulting halo--unresolved cross power spectrum is then
\begin{align}
    P_{\rm hm}^{\rm hu}(k|m)&=f_{\rm unr}[b_{\rm unr}b(m)\hat{P}^{\rm hu}(k)-P^{\rm hu}_{\rm exc}(k|m)]\nonumber\\
    &=F_{\rm unr}b(m)\hat{P}^{\rm hu}(k)-f_{\rm unr}P^{\rm hu}_{\rm exc}(k|m)
    \label{eq:hm_hu}
\end{align}
where the exclusion correction for the halo--unresolved cross term is
\begin{align}
    f_{\rm unr}P^{\rm hu}_{\rm exc}(k|m)&=4\pi\int_0^{R}r^2\ud r j_0(kr)\nonumber\\
    &\times[f_{\rm unr}+F_{\rm unr}b(m)\hat{\xi}^{\rm hu}(r)].
\end{align}
The functions $\hat{P}^{\rm hu}(k)$ and $\hat{\xi}^{\rm hu}(r)$ are specified in Section~\ref{sec:unresolved_ingredients}. Summing Equations~\ref{eq:hm_1h}, \ref{eq:hm_2h}, and \ref{eq:hm_hu}, the halo--matter power spectrum is
\begin{equation}
    P_{\rm hm}(k|m)=P^{\rm 1h}_{\rm hm}(k|m)+P^{\rm 2h}_{\rm hm}(k|m)+P^{\rm hu}_{\rm hm}(k|m)
    \label{eq:Phm_HEDRA}
\end{equation}

Similarly, the matter-matter power spectrum is 
\begin{align}
    P_{\rm mm}(k)&= \langle\delta^{\rm halo}\delta^{\rm halo}\rangle+2\langle\delta^{\rm halo}\delta^{\rm unr}\rangle+\langle\delta^{\rm unr}\delta^{\rm unr}\rangle \nonumber\\
    &=P_{\rm mm}^{\rm halo}(k)+2P_{\rm mm}^{\rm hu}(k)+P_{\rm mm}^{\rm uu}(k),
\end{align}
where the halo component is
\begin{align}
    P_{\rm mm}^{\rm halo}(k) &= P_{\rm mm}^{\rm 1h}(k)+P_{\rm mm}^{\rm 2h}(k)\nonumber\\
    P_{\rm mm}^{\rm 1h}(k) &= \int_{M_{\rm min}}^{M_{\rm max}}\ud m\bar{n}(m)\frac{U^2(k|m)}{\bar{\rho}^2}, \nonumber\\
    P_{\rm mm}^{\rm 2h}(k)
    &= \int_{M_{\rm min}}^{M_{\rm max}} \prod_{i=1}^{2}\left[\ud m_i\bar{n}(m_i)\frac{U(k|m_i)}{\bar{\rho}}\right]\nonumber\\
    &\times [b(m_1)b(m_2)\hat{P}(k)-P^{\rm hh}_{\rm exc}(k|m_1,m_2)],
\end{align}
and the halo--unresolved contribution $\langle\delta^{\rm halo}\delta^{\rm unr}\rangle$ is 
\begin{align}
    P_{\rm mm}^{\rm hu}(k)
    &=\int_{M_{\rm min}}^{M_{\rm max}}\ud m\bar{n}(m) \frac{U(k|m)}{\bar{\rho}}\nonumber\\
    &\times [F_{\rm unr}b(m)\hat{P}^{\rm hu}(k)-f_{\rm unr}P^{\rm hu}_{\rm exc}(k|m)].
\end{align}

As for the halo--unresolved contribution, we assume that the unresolved auto power spectrum can be expressed in terms of a scale-dependent function $\hat{P}^{\rm uu}(k)$ and an amplitude $b_{\rm unr}^2$, yielding
\begin{align}
    P_{\rm mm}^{\rm uu}(k) 
    &=f^2_{\rm unr}b_{\rm unr}^2\hat{P}^{\rm uu}(k)=F_{\rm unr}^2\hat{P}^{\rm uu}(k).
\end{align}
There is no exclusion correction because we assume no self-exclusion for the unresolved component. The prescription for $\hat{P}^{\rm uu}(k)$ is given in Section~\ref{sec:unresolved_ingredients}.


To improve the small-scale accuracy, we additionally consider the correction from the subhalos. Following R. K. Sheth and B. Jain~\cite{Sheth2003Substructure}, we model the subhalo contribution
to $P_{\rm mm}$ under the following assumptions: (1) the total density profile of the host halo is the sum of the smoothly distributed mass and the subhalo contribution; (2) subhalos are much smaller than the host and can be treated as point masses when evaluating the cross terms; (3) the spatial distribution of subhalos follows that of the particles; (4) subhalos contribute only a small fraction of the total mass. Under these assumptions, the derivation in~\ref{app:subhalo_term} yields the following effective subhalo correction:
\begin{align}
    P_{\rm mm}^{\rm sub}(k) &= \int_{M_{\rm min}}^{M_{\rm max}} \bar{n}(M_{\rm host})\ud M_{\rm host}\nonumber\\
    &\times \int_{M_{\rm sub\_min}}^{M_{\rm host}} \bar{n}_{\rm sub}(m|M_{\rm host})\frac{U^2_{\rm sub}(k|m)}{\bar{\rho}^2} \ud m, 
    \label{eq:subhalo_term}
\end{align}
where $U_{\rm sub}(k|m)$ is the Fourier transform of the subhalo density profile, and $\bar{n}_{\rm sub}(m|M_{\rm host})$ is the mean number of subhalos per unit subhalo mass in a host of mass $M_{\rm host}$.

The total non-linear matter power spectrum is then given by combining the halo, cross, and unresolved terms with the subhalo term:
\begin{align}
    P_{\rm mm}(k) &= P_{\rm mm}^{\rm 2h}(k)+P_{\rm mm}^{\rm 1h}(k) + P^{\rm sub}_{\rm mm}(k)\nonumber \\
    &+2P_{\rm mm}^{\rm hu}(k) \nonumber \\
    &+P^{\rm uu}_{\rm mm}(k).
    \label{eq:Pmm_HEDRA}
\end{align}

\subsection{Improvements on the model ingredients} 
\label{sec:ingredients}
In this section, we summarize the halo-model ingredients adopted for the $\Rid$-catalog in HEDRA. The catalog construction and calibration of its halo properties are described in detail in Paper~I \cite{HEDRAI}. 

\subsubsection{Halo profile and total mass}
We describe the halo density profile via the Einasto profile
\begin{equation}
    \rho_{\rm h}(r) = \rho_{\rm s}{\rm exp}\left(-\frac{2}{\alpha}\left[\left(\frac{r}{r_{\rm s}}\right)^{\alpha}-1\right]\right),
\end{equation}
where $\rho_{\rm s}$ and $r_{\rm s}$ are the scale density and scale radius, and $\alpha$ is the shape parameter that governs the curvature of the profile. The profile normalization is fixed by requiring the mass enclosed within $\Rvir$ to equal $\Mvir$. 
For a given $\Mvir$, the concentration $c=\Rvir/r_{\rm s}$ is obtained using the $c-M_{\rm vir}$ relation 
\begin{equation}
    c = c_{\rm \Lambda}\frac{D(z_{\rm f})}{D_{\Lambda}(z_{\rm f})} \frac{D_{\Lambda}(z)}{D(z)},
    \label{eq:concentration}
\end{equation}
where $c_{\rm \Lambda}$ is the concentration predicted by B. Diemer and M. Joyce~\cite{Diemer19concentration}. The growth-factor ratios account for the dynamical dark-energy correction proposed by K. Dolag et al.~\cite{Dolag04concentration}. $D(z)$ and $D_{\Lambda}(z)$ are the linear growth factors within a dark-energy model and its $\Lambda{\rm CDM}$ equivalent, and $z_{\rm f}$ is a reference redshift. In this work, we choose $z_{\rm f}=4.5$. The parameter $\alpha$ is obtained via
\begin{equation}
    \alpha = 0.155+\frac{a_1\alpha_{\rm eff}^{0.5}}{\left[1+(\nu_{\rm vir}/a_2)^{-4}\right]},
    \label{eq:alpha_relation}
\end{equation}
where $\alpha_{\rm eff}= -\mathrm{d}\ln D(z)/\mathrm{d}\ln(1+z)$ is the effective linear growth rate of the Universe, and $a_1=0.141$ and $a_2=2.147$ are the best-fitting parameters of this relation.

According to the results of Paper~I \cite{HEDRAI}, the halo mass function $\bar{n}$ and linear bias $b$ exhibit approximately universal behavior in terms of $\nu_{\rm ein}=\nu(M_{\rm ein})$, where $M_{\rm ein}$ is the total mass enclosed in the Einasto profile expressed as
\begin{align}
    M_{\rm ein} =\frac{4\pi\rho_{\rm s}r_{\rm s}^3}{\alpha}\left(\frac{\alpha}{2}\right)^{3/\alpha}\Gamma(3/\alpha){\rm exp}(2/\alpha), \label{eq:Einasto_total_mass}
\end{align}
where $\Gamma(x)$ is the gamma function. 

\subsubsection{Halo Demographics}
\label{sec:halo_demographics}
Expressing the halo mass function $\bar{n}(m)$ with Equation~\ref{eq:num_to_fnu}, the corresponding multiplicity function can be described by the following universal functional form
\begin{equation}
    f(\nu_{\rm ein}) = A\sqrt{\frac{2a\nu_{\rm ein}^2}{\pi}}\exp\left(-\frac{a\nu_{\rm ein}^2}{2}\right)\left(1 + C\nu_{\rm ein}^{-2p}\right),
    \label{eq:MF_DHM}
\end{equation}
where $A=0.693$, $a=0.711$, $C=0.444$, and $p=-0.761$. For the $\Rid$-catalog, the universal HMF prescription achieves $\approx7\%$ accuracy, which facilitates modeling the HMF in a wide cosmological parameter range. The universality degrades at higher $\nu_{\rm ein}$, which means the HMF prediction becomes less accurate at high redshift and at the high-mass end. Fortunately, high-mass halos are exponentially rare, so their contributions are subdominant; at high redshifts, the halo component is also subdominant compared with the unresolved component. These considerations reduce the impact of departures from universality on the predicted power spectrum. We examine the remaining uncertainty associated with the HMF in Section~\ref{sec:discussion_1}.

Similarly, the linear halo bias $b(\nu_{\rm ein})$ of $\Rid$-halos can also be modeled by a universal form
\begin{equation}
    b(\nu_{\rm ein})=1+\frac{1}{\delta_{\rm c}}\left[a\nu_{\rm ein}^2-1+\frac{2pC}{C+\nu_{\rm ein}^{2p}}\right], \label{eq:bias_PBS}
\end{equation}
with the parameters $a=0.716$, $p=-0.950$, $C=0.218$. The linear halo bias is used to estimate $F_{\rm unr}$ and to calculate $P_{\rm hm}$ (Equation~\ref{eq:Phm_HEDRA}) and $P_{\rm mm}$ (Equation~\ref{eq:Pmm_HEDRA}).

\begin{figure}[H]
	\includegraphics[width=\columnwidth]{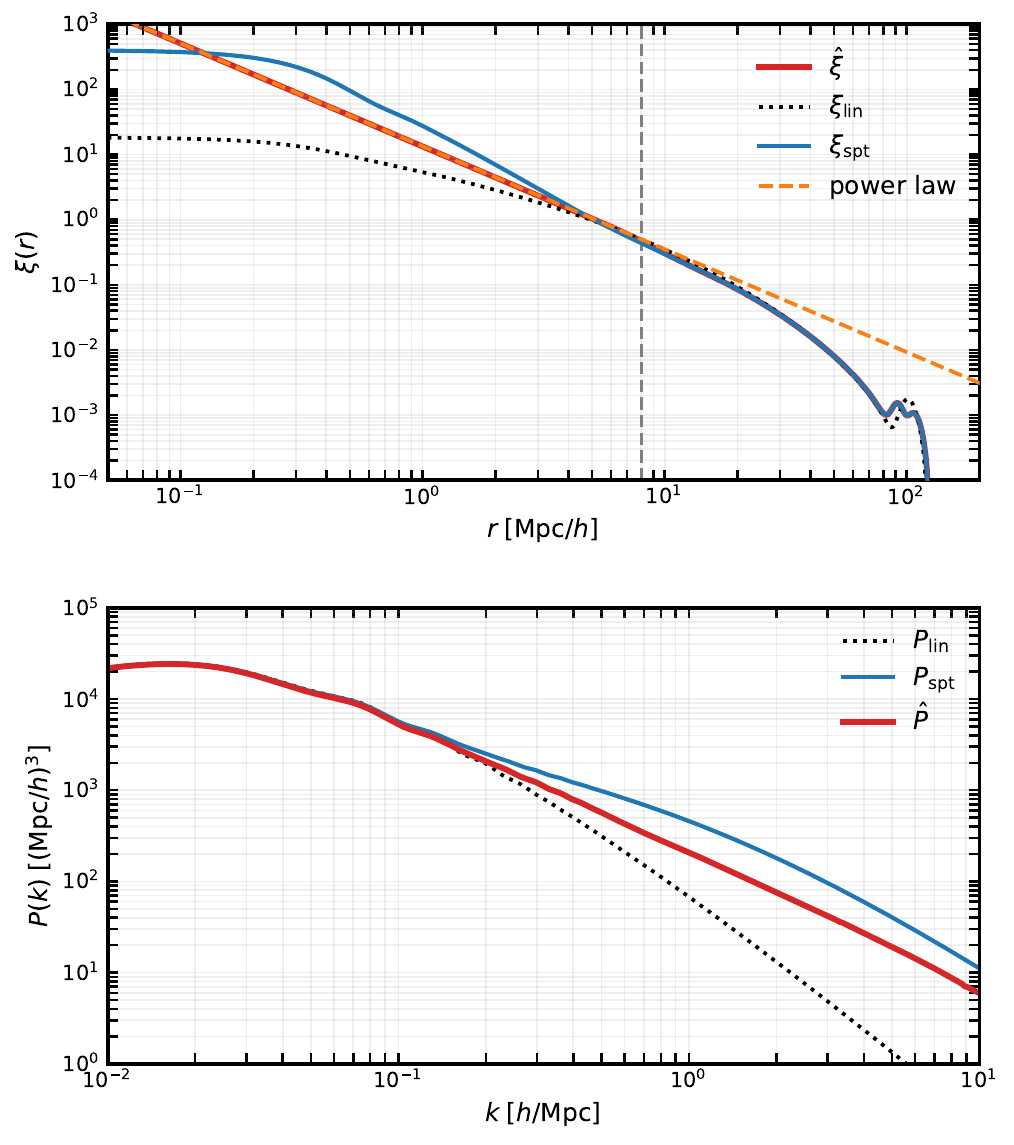}
    \caption{{\textbf{Top}: illustration of the real-space correlation function $\xi(r)$ for Planck 2018 cosmology at redshift 0. We show the linear correlation function $\xi_{\rm lin}$ (black dotted), the one-loop correlation function $\xi_{\rm spt}$ (blue solid line), the power law $\xi(r)=A_{\rm hh}(r/r_t)^{-\gamma}$ (orange dashed), and the unit correlation $\hat{\xi}$ (red solid). The gray dashed vertical line marks $r_{\rm t}=8\ \mathrm{Mpc}/h$. \textbf{Bottom}: illustration of the linear spectrum $P_{\rm lin}$ (black dotted), the one-loop spectrum $P_{\rm spt}$ (blue solid), and $\hat{P}$ (red solid).}}
    \label{fig:unit_halo_power}
\end{figure}

The halo-halo power spectrum is modeled as follows. On large scales, the halo-halo correlation function is expected to converge to the perturbation theory (PT) prediction. We find that using one-loop SPT rather than linear theory improves the predictions for $P_{\rm hm}$ and $P_{\rm mm}$. We therefore adopt
\begin{equation}
    \hat{\xi}^{l}_{\rm hh}(r)=\mathcal{F}^{-1}[P_{\rm SPT}(k)],
\end{equation}
where $P_{\rm SPT}(k)$ is the one-loop power spectrum given by standard (Eulerian) perturbation theory (SPT). In this work, we compute the one-loop power spectrum via \textsc{FAST-PT} \cite{McEwen2016FASTPT}. This improvement may arise because one-loop PT includes large-scale effects, such as pre-virialization~\cite{Suto1991previriliazation}. On quasi-linear scales, the halo-halo correlation functions of the $\Rid$-catalog exhibit a near-universal behavior that can be fit by a power law
\begin{equation}
    \hat{\xi}_{\rm hh}^{q}(r)\approx A_{\rm hh}\left(\frac{r}{r_t}\right)^{-\gamma},
    \label{eq:xihh_unit}
\end{equation}
where the slope $\gamma=1.58$, the transition scale is set as $r_{t}=8\mpch$, and the amplitude is fixed by $A_{\rm hh}=\hat{\xi}_{\rm hh}^{l}(r_{\rm t})$ to ensure continuity. Combining the large-scale and quasi-linear behaviors, we model the unit halo-halo correlation function by smoothly splicing these two forms
\begin{equation}
    \hat{\xi}(r)=\hat{\xi}^{l}_{\rm hh}(r)+W(r)[\hat{\xi}^{q}_{\rm hh}(r)-\hat{\xi}^{l}_{\rm hh}(r)],
    \label{eq:unit_xihh}
\end{equation}
where $W(r)$ is the window function satisfying $W(r\rightarrow0)\sim1$ and $W(r\rightarrow\infty)\sim0$. In this work, we use the following window function
\begin{equation}
    W(r) = \frac{1}{2}\left[1 - \tanh\left(\frac{r - r_{\rm t}}{\Delta r}\right)\right],
\end{equation}
where $r_{t}=8\mpch$ and $\Delta r=2\mpch$. The unit halo power spectrum $\hat{P}(k)$ in Equation~\ref{eq:Phh_exc} can be obtained by transforming $\hat{\xi}(r)$ into Fourier space
\begin{equation}
    \hat{P}(k) = \mathcal{F}[\hat{\xi}(r)].
    \label{eq:unit_Phh}
\end{equation}
For illustration, we show the unit halo correlation $\hat{\xi}$ and unit halo power $\hat{P}(k)$ for Planck 2018 cosmology at $z=0$ in Figure~\ref{fig:unit_halo_power}.

With the linear-bias prescription adopted above, the two-halo term of the halo-halo power spectrum can be written as 
\begin{align}
    P^{\rm 2h}_{\rm hh}(k|m_1,m_2) &= b(m_1)b(m_2)\hat{P}(k) \nonumber\\
    &-P^{\rm exc}_{\rm hh}(k|m_1,m_2),
\end{align}
where the exclusion term $P^{\rm exc}_{\rm hh}(k|m_1,m_2)$ is given by Equation~\ref{eq:exclusion_term}. Since $\hat{\xi}_{\rm hh}^{q}(r)$ is modeled by a power law (Equation~\ref{eq:xihh_unit}) and $b(m_1)b(m_2)\hat{\xi}_{\rm hh}^{q}(r)\gg1$ within the exclusion region, $P^{\rm exc}_{\rm hh}$ can be approximated analytically as
\begin{align}
    &P^{\rm exc}_{\rm hh}(k|m_1,m_2) \nonumber\\
    &\approx b(m_1)b(m_2)\frac{4\pi A_{\rm hh}r_t^{\gamma}}{k^{3-\gamma}} \int_0^{kR_{\rm ex}} t^{1-\gamma} \sin(t)\ud t,
    \label{eq:exclusion_term_analytical}
\end{align}
where $\gamma$, $r_t$, and $A_{\rm hh}$ are the parameters of Equation~\ref{eq:xihh_unit}.

\subsubsection{Subhalo ingredients}
To compute the subhalo term, we also need to specify the subhalo density profile $\rho_{\rm sub}(r)$ and the subhalo mass function $\bar{n}_{\rm sub}$. For $\rho_{\rm sub}(r)$, we assume that a subhalo profile follows an Einasto form truncated at the radius $\Rvir$ corresponding to its mass $m$, since subhalos experience strong tidal effects inside their hosts and are expected to retain only the bound structure within a finite radius. Thus, the k-space subhalo profile is 
\begin{equation}
    U_{\rm sub}(k)=\int_0^{r_{\rm vir}}4\pi r^2\rho_{\rm sub}(r)\frac{\sin(kr)}{kr}\ud r.
\end{equation}
The parameters of the Einasto profile are determined as functions of subhalo mass using the concentration $c$ and shape-parameter $\alpha$ models described by Equations~\ref{eq:concentration} and \ref{eq:alpha_relation}. We model the evolved subhalo mass function as
\begin{equation}
    \bar n_{\rm sub}(m|M_{\rm host})
    =\frac{A_{\rm sub}}{m}\frac{M_{\rm host}}{M_0}
    \left(\frac{m}{M_0}\right)^{-\alpha_{\rm sub}},
\end{equation}
where $M_0=10^{10}\msunh$, $\alpha_{\rm sub}=0.95$, $\bar n_{\rm sub}(m|M_{\rm host})$ is the mean number of subhalos per unit subhalo mass, and $A_{\rm sub}$ is the dimensionless amplitude.

\subsubsection{Ingredients of the unresolved component}
\label{sec:unresolved_ingredients}
To calculate the halo--unresolved cross contributions, $P_{\rm hm}^{\rm hu}$ and $P_{\rm mm}^{\rm hu}$, we need to specify $\hat{P}^{\rm hu}(k)$. The tests presented in \ref{app:ingredients_unresolved} show that the linear power spectrum provides the best overall agreement across the redshifts considered. This suggests that the cross-correlation between halo centers and unresolved matter is approximately described by linear theory. We therefore adopt $\hat{P}^{\rm hu}(k)=P_{\rm lin}(k)$ for both cross contributions.

For the unresolved auto contribution, adopting the linear power spectrum for $\hat{P}^{\rm uu}(k)$ underpredicts the small-scale power at high redshift, as shown in \ref{app:ingredients_unresolved}. This deficit suggests that the unresolved component exhibits beyond-linear clustering on scales smaller than the typical halo size. After experimenting with some choices, we find that the one-loop SPT power spectrum provides the best overall agreement. We therefore adopt $\hat{P}^{\rm uu}(k)=P_{\rm SPT}(k)$.

\subsubsection{Cosmological optimization for undetermined ingredients}
\label{sec:ing_unidetermined}
Most ingredients in HEDRA are calibrated directly from the simulations, as described in Paper~I. Two quantities, the radius ratio $\Rid/\Rvir$ and the normalization of the subhalo mass function $A_{\rm sub}$, have not been calibrated across $w_0w_a{\rm CDM}+\Sigma m_{\nu}$ cosmologies and require additional cosmology-dependent prescriptions in the present implementation. To capture their cosmological dependence, we parameterize these quantities and constrain the free parameters by fitting the matter power spectra from all \textsc{KUN} cosmologies over $0.01<k/[\kmpch]<10$ and five redshifts $z=0$, $0.5$, $1$, $2$, and $3$. The parameterizations are presented below.

According to Y. Zhou and J. Han~\cite{Zhou2026accretion}, $\Rid/\Rvir$ shows strong dependence on the recent mass accretion rate (MAR) $\Gamma$, while exhibiting only weak dependence on halo mass. The ratio $\Rid/\Rvir$ in terms of $\Gamma$ can be parameterized as
\begin{equation}
    \frac{\Rid}{\Rvir}=A+Be^{-\Gamma/C}.
    \label{eq:radii_ratio}
\end{equation}
However, at present, there is no comprehensive study of halo accretion rates across dynamical dark energy cosmologies. To determine $\Rid/\Rvir$, we simplify Equation~\ref{eq:radii_ratio} as follows. For a given cosmology and redshift, we assume that the $\Gamma$ at a representative halo mass is proportional to the linear growth rate $\alpha_{\rm eff}$. Given the weak mass dependence of $\Rid/\Rvir$, we use $\alpha_{\rm eff}$ as a proxy for the $\Gamma$ and write
\begin{equation}
    \left\langle\frac{\Rid}{\Rvir}\right\rangle
    =A_r+B_re^{-\alpha_{\rm eff}/C_r},
\end{equation}
where $A_r=a_0+a_1\sigma_8(z)$. $B_r$ and $C_r$ are near cosmology-independent. The fitted values are $a_0=1.41$, $a_1=-0.65$, $B=2.78$, and $C=0.78$.

Another undetermined physical ingredient is the subhalo mass function (SHMF). In J. Han et al.~\cite{Han2016SHMF}, the evolved SHMF is calibrated in a specific cosmology, so its parameters, $A_{\rm sub}$ and $\alpha_{\rm sub}$, may retain cosmological and redshift dependencies. Over the cosmological parameter space considered here, we fix $\alpha_{\rm sub}=0.95$, independent of cosmology and redshift. For $A_{\rm sub}$, after experimenting with several functional forms, we find that the following parameterization provides good agreement with the matter power spectra:
\begin{equation}
    A_{\rm sub}(z)
    =[e_0+e_1w]\,
    \sigma_8(z)^{f_0+f_1w},
\end{equation}
where $w=w0+(1-a)w_a$. The coefficients are $e_0=-0.0060$, $e_1=-0.0622$,
$f_0=-1.3943$, and $f_1=-0.4533$.

We emphasize that these prescriptions provide effective parameterizations of physically motivated ingredients. Their fitted values may also absorb inaccuracies in other ingredients, and therefore should not be interpreted as direct measurements of the corresponding halo properties. Further tests against these properties would help refine their physical interpretation.

\section{Results}
\label{sec:results}
\subsection{Matter-matter power spectrum}
\label{sec:illustration}
\begin{figure}[H]
	\includegraphics[width=\linewidth]{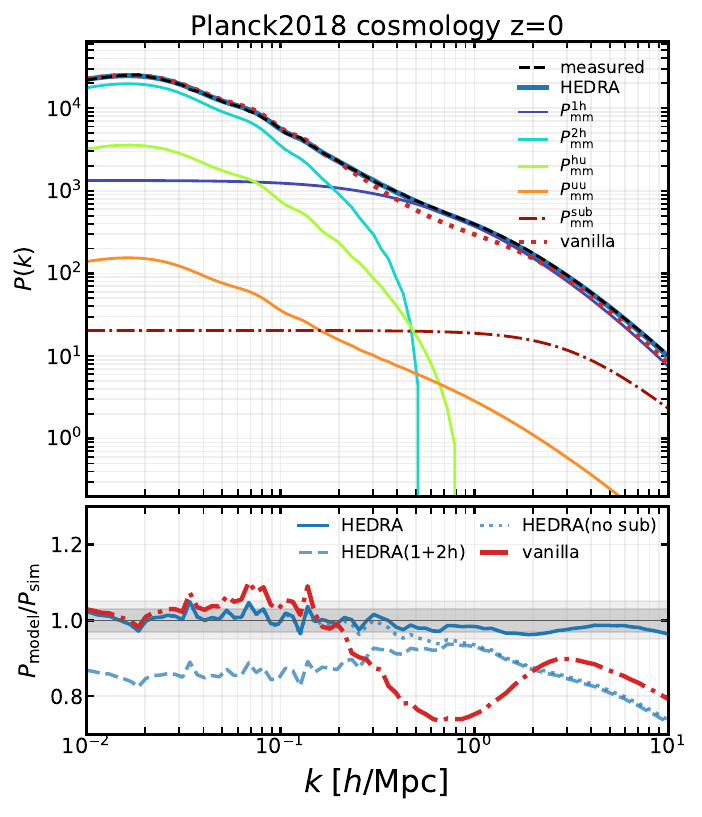}
    \caption{{Illustration of HEDRA in the Planck 2018 cosmology at $z=0$. The upper panels show the measured power spectrum (black dashed curve) and the HEDRA terms entering the $P_{\rm mm}$ calculation (colored curves). The lower panels show the ratio of the HEDRA prediction to the simulation result. For comparison, we also show the result of the vanilla halo model in the top and bottom panels (red dashed curves).  The light and dark shaded regions indicate deviations of $5\%$ and $3\%$, respectively}}
    \label{fig:HEDRA_illustration_planckz0}
\end{figure}

For illustration, we decompose the HEDRA  prediction of $P_{\mathrm{mm}}$ into the individual terms of Equation~\ref{eq:Pmm_HEDRA} in the Planck 2018 cosmology at $z=0$, as shown in the top panel of Figure~\ref{fig:HEDRA_illustration_planckz0}. In this case, the halo component, $P^{\mathrm{1h}}_{\rm mm}+P^{\mathrm{2h}}_{\rm mm}$, dominates the total power spectrum
with clustering fraction $F_{\rm halo}\simeq 0.9$. On large scales, the two-halo term is dominant and converges to the linear power spectrum scaled by a factor of $F_{\rm halo}^2$. In the transition regime, halo exclusion rapidly suppresses the two-halo term, while the one-halo term becomes increasingly important. On small scales, the one-halo term dominates the nonlinear matter power spectrum. The bottom panel of Figure~\ref{fig:HEDRA_illustration_planckz0} shows the ratio of $P^{\mathrm{1h}}_{\rm mm}+P^{\mathrm{2h}}_{\rm mm}$ to the total power spectrum. Although the halo component qualitatively captures the shape of the nonlinear matter power spectrum, it does not reproduce $P_{\mathrm{mm}}$ accurately because a fraction of the matter lies outside halos. Including the halo--unresolved and unresolved auto terms brings the large-scale prediction into agreement with linear theory and yields an accuracy of approximately $3\%$ for $k<1\kmpch$. However, the prediction still underestimates the power by approximately $20\%$ on smaller scales. Adding $P_{\mathrm{sub}}$ improves the small-scale accuracy, bringing the final HEDRA prediction to $\sim3\%$ level for the Planck 2018 cosmology at $z=0$.

For comparison, we show the vanilla halo-model prediction calculated using Equation~\ref{eq:vhm_Pmm}, with ingredients calibrated from the \textsc{ROCKSTAR} catalog and the halo mass integrated from zero to infinity. On large scales, the vanilla halo model approaches the linear power spectrum, while there is a $ 10\%$ over-prediction at $k\sim 0.07\kmpch$. This is because the vanilla halo model neglects halo exclusion and crudely combines the linear power spectrum with the one-halo term, causing an excess of power. In the transition region between the one-halo and two-halo terms, there is a significant underprediction of $20\%$ at $k\sim 0.7\kmpch$. This deficit results from truncating halo profiles at $\Rvir$, which omits the contribution from matter in the extended halo outskirts. On small scales, the vanilla model underpredicts the power by about
$10\%$, partly because it lacks a subhalo contribution. In the HEDRA framework, these issues are largely alleviated, leading to a remarkable improvement over the vanilla halo model.

\begin{figure*}[htbp]
	\includegraphics[width=\textwidth]{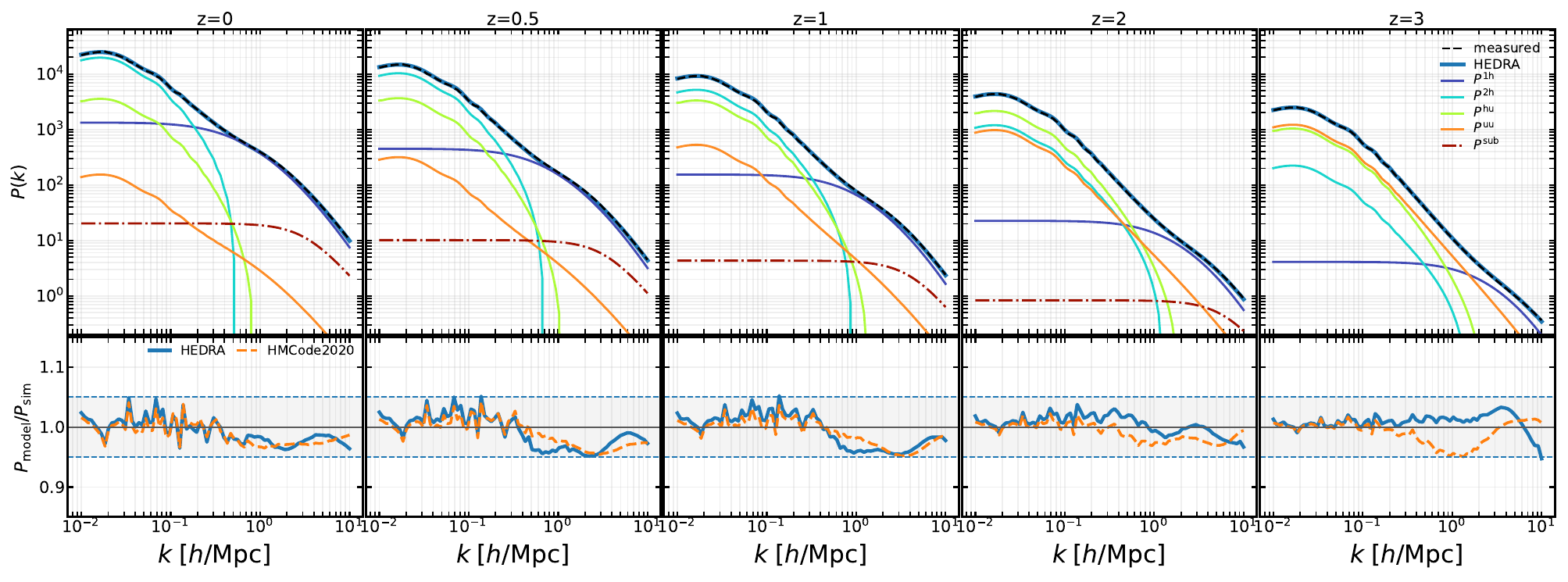}
    \caption{{Illustration of HEDRA for different reshifts. The upper panels show the power spectrum from the c0000 (Planck 2018 cosmology) simulation as black dashed curves, together with the corresponding HEDRA components as colored curves. From left to right, the panels show results at \(z=0\), \(0.5\), \(1\), \(2\), and \(3\). The lower panels show the ratio of the HEDRA prediction to the simulation result in blue, while the ratio for HMCODE2020 is shown in orange for reference. The dashed lines indicate the $5\%$ errors.}}
    \label{fig:HEDRA_illustration}
\end{figure*}

The top panels of Figure~\ref{fig:HEDRA_illustration} show the HEDRA predictions for the Planck 2018 cosmology at $z=0$, $0.5$, $1$, $2$, and $3$. As redshift increases, $F_{\rm unr}$ increases and $F_{\rm halo}$ decreases, making the halo--unresolved and unresolved auto terms increasingly important on large and intermediate scales. At $z=2$ and $3$, structure formation is less developed and $F_{\rm unr}$ exceeds $F_{\rm halo}$. The unresolved component therefore becomes dominant on large and intermediate scales, and the prediction approaches the one-loop perturbative description.

\begin{figure*}[htbp]
	\includegraphics[width=\textwidth]{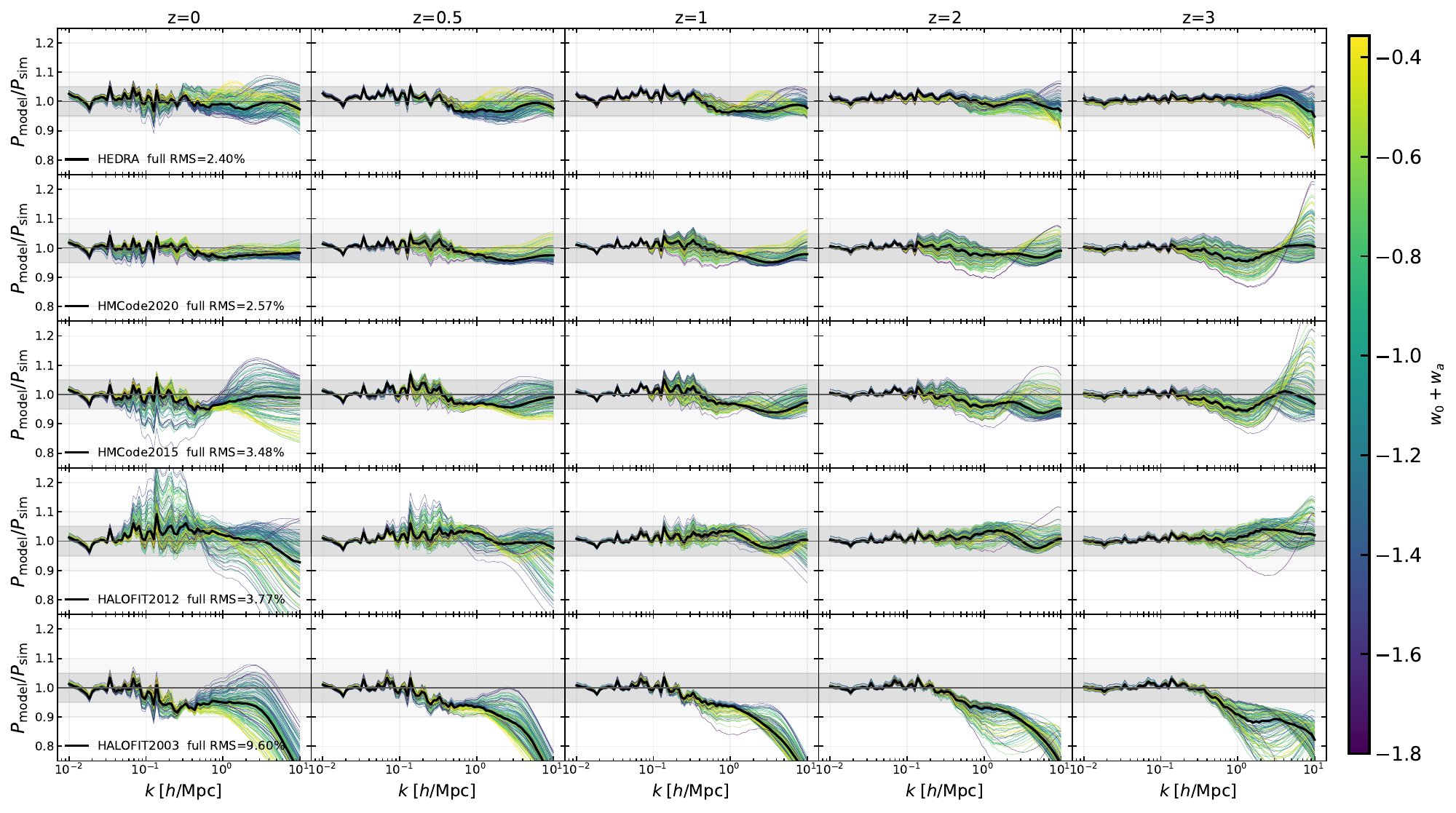}
    \caption{{Comparison of different matter power-spectrum prediction schemes with the KUN simulation suite. The cosmologies are color-coded according to \(w_0+w_a=w(a\rightarrow0)\). In each panel, the colored curves show the ratios for individual KUN cosmologies, while the black curve shows the mean ratio across all 129 cosmologies. From left to right, the columns show results at \(z=0\), \(0.5\), \(1\), \(2\), and \(3\). From top to bottom, the rows correspond to HEDRA, HMCODE2020, HMCODE2015, HALOFIT12, and HALOFIT03, respectively. The light and dark shaded regions indicate deviations of \(10\%\) and \(5\%\), respectively.}}
    \label{fig:HEDRA_comparison}
\end{figure*}

Figure~\ref{fig:HEDRA_comparison} compares HEDRA, HMCODE2020, HMCODE2015, HALOFIT12, and HALOFIT03 with the 129 KUN simulations at $z=0$, $0.5$, $1$, $2$, and $3$, over $10^{-2}<k/[\kmpch]<10$. The cosmological parameter ranges are given in Equation~\ref{eq:parameter_range}.

HALOFIT describes the nonlinear matter power spectrum using fitting functions inspired by the halo model. The original prescription by R. E. Smith et al.~\cite{Smith2003HALOFIT} was updated by R. Takahashi et al.~\cite{Takahashi2012HALOFIT} using higher-resolution simulations. As shown in Figure~\ref{fig:HEDRA_comparison}, HALOFIT03 is generally accurate to about $10\%$ for $k<1\kmpch$, but underpredicts the power by approximately $20$--$30\%$ at smaller scales. HALOFIT12 substantially reduces this deficit, achieving approximately $5\%$ accuracy at $z\geq1$ for most KUN cosmologies. Its performance degrades at lower redshifts, particularly for cosmologies with $w_0+w_a>-1$, reflecting its limited applicability beyond the dark-energy parameter range used for calibration.

HMCODE retains the halo-model decomposition into one- and two-halo terms, supplemented by calibrated modifications to the halo profiles and the transition between the two regimes. Against the KUN simulations, HMCODE2015 achieves an RMS error of $3.48\%$, although deviations exceed $10\%$ in some cosmologies at the lowest and highest redshifts.
At $z=0$, the large deviations occur in cosmologies with smaller $w(a\rightarrow0)$, which implies that the modeling of HMCODE2015 does not completely capture the dependence on dark energy. The high-redshift deviation does not show a clear dependence on dark energy. HMCODE2020 performs best among the other analytical models considered here with an RMS error of 2.57 per cent, and the error rarely exceeds 5 per cent at low redshifts. 

As a model based on the physical $\Rid$-halo catalog, HEDRA predicts $P_{\rm mm}$ using physically motivated ingredients without additional artificial modifications, which differs from other analytical approaches considered in this section. As shown in the top panels of Figure~\ref{fig:HEDRA_comparison}, HEDRA's prediction matches the simulated power spectra with an RMS error of $2.40\%$ at $z=0-3$ and covers $10^{-2}<k/[\kmpch]<10$, very close to the performance of HMCODE2020 and better than all other models shown here. The error rarely exceeds 10 per cent. The worst performance (17 per cent) occurs at the smallest scales at $z=3$. 
At redshifts 2 and 3, HEDRA slightly outperforms HMCODE2020 overall, consistent with the increasing importance of the perturbatively modeled unresolved component shown in Figure~\ref{fig:HEDRA_illustration}. In the transition regime, deviations generally remain within $5\%$, demonstrating a substantial improvement over the vanilla halo model.

For $1<k/[\kmpch]<5$ at $z=0$ and $0.5$, HEDRA overpredicts the power spectrum in some cosmologies with large $w_0+w_a$. In Section~\ref{sec:discussion_1}, we examine representative cases and show that inaccuracies in the universal HMF prescription account for much of this excess. Additional deviations occur at the smallest scales, particularly at $z=0$ and $z=3$, where uncertainties in the halo profiles and subhalo contribution may affect the predictions. A systematic deviation of approximately $5\%$ also appears at $0.5<k/[\kmpch]<1$ at $z=0.5$ and $1$. This range overlaps the scales on which exclusion affects the two-halo and halo--unresolved terms. This systematic bias may suggest that our current modeling still misses some contributions in the transition region from halos to large-scale structures. Possible contributions include quasi-linear evolution of the unresolved component and clustering associated with sheets and filaments during the transition from perturbations to collapsed halos.

Additional comparisons of HEDRA and HMCODE2020 with numerical emulators are presented in \ref{app:emulator}.


\subsection{Halo-matter power spectrum}
\label{sec:Phm}
\begin{figure*}[htbp]
	\includegraphics[width=\textwidth]{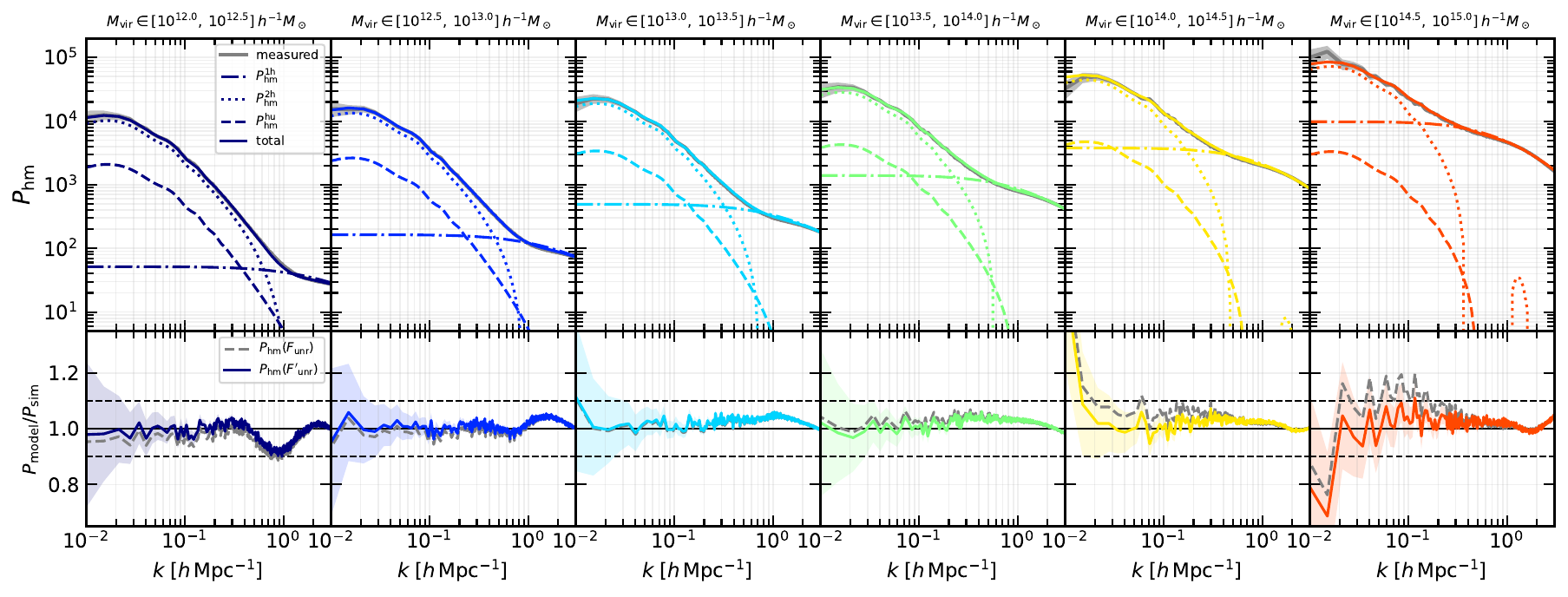}
    \caption{{Illustration of Halo-matter power spectra at redshift 0.5. From left to right, different columns correspond to the different halo masses $M$. \textbf{Upper panel}: the one-halo (dot-dashed), two-halo (dotted), and halo-unresolved (dashed) terms of the halo-matter power spectrum predicted by HEDRA with an effective halo--unresolved coupling $F_{\rm unr}'$. The gray and colored solid curves are the measured and predicted $P_{\rm hm}$. \textbf{Lower panel}: the ratio of prediction to measurement. The gray dashed and colored solid curves correspond to the results of $P_{\rm hm}$ computed using $F_{\rm unr}$ (Equation~\ref{eq:unr_fraction}) and $F_{\rm unr}'$. The colored bands indicate the uncertainty of the power spectrum measurement. The dashed lines mark the $10\%$ region.}}
    \label{fig:HEDRA_Phm_illustration}
\end{figure*}

In this section, we present the $P_{\rm hm}$ predictions of HEDRA. First we show the HEDRA performance in c0000 at $z=0.5$ in Figure~\ref{fig:HEDRA_Phm_illustration} as illustration. The grey curves in lower
panels of the figure show the baseline predictions
obtained from Equation~\ref{eq:Phm_HEDRA} using the global closure
$F_{\rm unr}=1-F_{\rm halo}$, as required by local mass conservation~\ref{eq:local_mass_conservation}. These
predictions exhibit mass-dependent residuals on large scales: $P_{\rm hm}$ is
underpredicted in the low-mass bins and overpredicted in the high-mass bins. This behavior can be understood as a mass-dependent effective coupling between
halos and the unresolved component,
\begin{equation}
    F_{\rm unr}'(m)=f_{\rm unr}b_{\rm unr}^{\rm eff}(m),
\end{equation}
where $f_{\rm unr}$ is the unresolved mass fraction and
$b_{\rm unr}^{\rm eff}(m)$ is the effective bias governing its
cross-correlation with halos of mass $m$.

We estimate this coupling from the large-scale relation,
\begin{equation}
    F_{\rm unr}'(m)
    =1-\frac{P_{\rm hm}^{\rm 1h}(k|m)+P_{\rm hm}^{\rm 2h}(k|m)}
    {b(m)P_{\rm lin}(k)}.
\end{equation}
We evaluate the right-hand side using our model ingredients and average it over $k<0.1\kmpch$. The resulting $F_{\rm unr}'(m)$ replaces $F_{\rm unr}$ in Equation~\ref{eq:hm_hu}, while $f_{\rm unr}$ remains unchanged. Unless otherwise stated, we use this effective coupling in the $P_{\rm hm}$ predictions below.

For the Planck 2018 cosmology at $z=0.5$, Figure~\ref{fig:HEDRA_Phm_illustration} shows that HEDRA predicts $P_{\rm hm}$ to approximately $10\%$ accuracy over the halo-mass range $10^{12}$--$10^{15}\,\msunh$. 
For $k\sim1\kmpch$, we find a $\sim9\%$ underprediction in the lowest-mass bin, which becomes smaller with increasing halo mass. Comparing the gray and colored curves in the bottom panels of Figure~\ref{fig:HEDRA_Phm_illustration}, we find that the effective halo--unresolved coupling $F_{\rm unr}'(m)$ indeed performs better
on large scales. The improvement from using $F_{\rm unr}'(m)$ reaches $\sim10\%$, depending on the halo mass.

\begin{figure*}[htbp]
	\includegraphics[width=\textwidth]{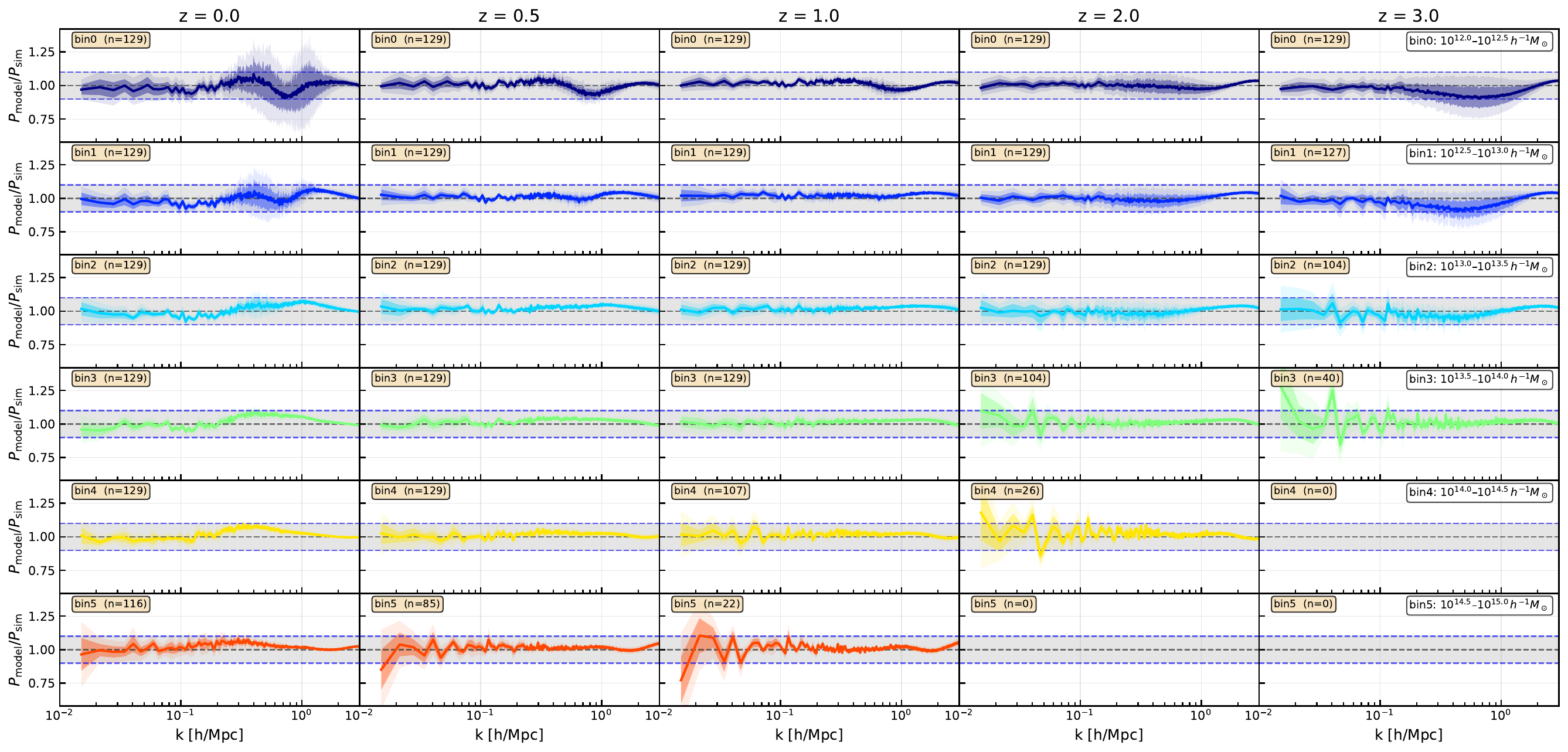}
    \caption{{Mean ratios of the predicted to the measured halo--matter power spectra over 129 KUN simulations. Different columns and rows correspond to different redshifts and halo masses, respectively. From top to bottom, the panels cover equally log-spaced mass bins from $10^{12}$ to $10^{15}\,h^{-1}{\rm M}_\odot$. The inner and outer colored bands indicate the $1\sigma$ and $2\sigma$ scatter around the mean, respectively. For a given redshift and cosmology, measurements in some mass bins are missing. The number $N$ in the upper-left corner of each panel gives the number of cosmologies with valid measurements in that mass bin.}}
    \label{fig:HEDRA_Phm_performance}
\end{figure*}

We compute $P_{\rm hm}$ using the equations introduced in Section~\ref{sec:framework} and the model ingredients described in Section~\ref{sec:ingredients}, and compare the predictions with the KUN simulations, as shown in Figure~\ref{fig:HEDRA_Phm_performance}.
For the six mass bins spanning $10^{12}$--$10^{15}\,\msunh$, HEDRA predicts $P_{\rm hm}$ to $\approx10\%$ accuracy at all redshifts. At high redshift, HEDRA systematically underpredicts
$P_{\rm hm}$ by about $10\%$ on transition scales, possibly owing
to the uncertainties in $P_{\rm hh}$ on the same scales, as we will discuss in the next section. On large scales, the mean ratio does not always converge to unity because the halo bias $b(M)$ entering $P_{\rm hm}$ is a prediction of HEDRA rather than a direct measurement, and therefore inevitably carries uncertainty.

The low-mass deficit around $k\sim1\kmpch$ is particularly apparent at low redshift. In these bins, the halo--unresolved term contributes a larger fraction of $P_{\rm hm}$ on transition scales, making the prediction more sensitive to its modeling, as shown in~\ref{app:ingredients_unresolved}. This behavior suggests that the adopted prescription may not fully capture the redshift evolution of unresolved matter around low-mass halos.

A major advantage of HEDRA is its ability to predict $P_{\rm hh}$, $P_{\rm hm}$, and $P_{\rm mm}$ within a unified framework. These three-dimensional spectra provide the underlying ingredients for joint analyses of galaxy clustering, galaxy--galaxy lensing, and cosmic shear. With an appropriate prescription connecting galaxies to halos, HEDRA could therefore provide a common physical basis for modeling $3\times2$pt observables.

\subsection{Halo-halo power spectra}
In this section, we use HEDRA to predict the halo auto-power spectrum $P_{\rm hh}(k|m,m)$ and compare the results with the KUN simulations. Combining the one- and
two-halo terms, the halo auto-power spectrum can be written as
\begin{align}
    P_{\rm hh}(k|m,m)&=\frac{1}{\bar{n}(m)}+b_{\rm hh}^2(m)\hat{P}(k)-P^{\rm exc}_{\rm hh}(k|m_1,m_2).
\end{align}
Here $\bar{n}(m)$ is obtained from the mass function in Equation~\ref{eq:MF_DHM}. $\hat{P}(k)$ and $P^{\rm exc}_{\rm hh}$ are given by
Equations~\ref{eq:unit_Phh} and ~\ref{eq:exclusion_term_analytical}, respectively. Notice that $b_{\rm hh}(m)$ is generally distinct from $b(m)$ that modeled by Equation~\ref{eq:bias_PBS}, so it needs additional modeling. We estimate $b_{\rm hh}^2(m)$ by averaging the ratio
$[P_{\rm hh}(k|m,m)-1/\bar{n}(m)]/P_{\rm lin}(k)$ over $k<0.06\kmpch$. We find it exhibits a nearly universal trend, with approximately $10\%$ scatter across redshifts and cosmologies, although its universality is weaker than that of the linear bias $b(m)$ measured from $P_{\rm hm}(k|m)=b(m)P_{\rm mm}(k)$. To make the model predictive, we model $b_{\rm hh}$ using Equation~\ref{eq:bias_PBS}, with parameters $a=0.747$, $p=-1.198$, and $C=0.124$.

We measure the halo auto-power spectrum, $P_{\rm hh}$, in six halo-mass bins spanning $10^{12}\msunh$--$10^{15}\msunh$ across 129 KUN simulations and redshift 0, 0.5, 1, 2, and 3. Bins containing fewer than 400 halos are excluded from the analysis to ensure statistical robustness.

\begin{figure*}[htbp]
	\includegraphics[width=\textwidth]{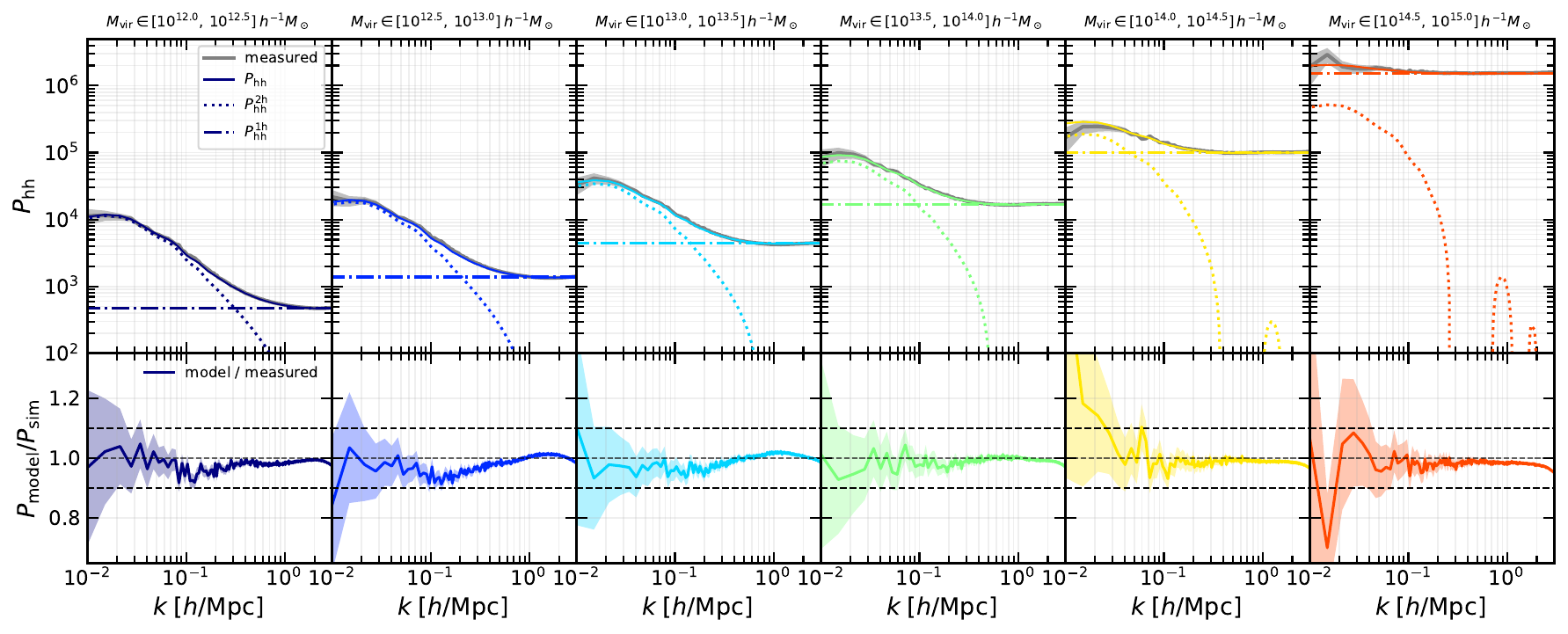}
    \caption{{Similar to Figure~\ref{fig:HEDRA_Phm_illustration}, but for the halo auto-power spectrum at redshift 0.5. The top panels show the measurement (gray solid), HEDRA prediction (colored solid), one-halo (dot-dashed), and two-halo (dashed) terms. The bottom panels show the ratio of model to simulated power specrta with the uncertainty of the power spectrum measurement colored by bands indicate }}
    \label{fig:HEDRA_Phh_illustration}
\end{figure*}

As an illustration, we show the HEDRA predictions for the six mass bins in the Planck 2018 cosmology at $z=0.5$ in Figure~\ref{fig:HEDRA_Phh_illustration}. For the auto-spectrum, the one-halo term is simply the shot noise $1/\bar{n}(m)$. The two-halo term is suppressed around the corresponding exclusion scale. As halo mass increases, the shot-noise term becomes larger and eventually dominates over the two-halo term. For the masses shown in Figure~\ref{fig:HEDRA_Phh_illustration}, the HEDRA predictions agree with the measurements to within approximately $10\%$. A deviation of $7$--$8\%$ appears in the low-mass bins around $k\sim0.1\kmpch$, close to the transition between the perturbative and power-law descriptions of the unit halo correlation. This feature indicates limitations in the adopted interpolation between the two regimes.

\begin{figure*}[htbp]
	\includegraphics[width=\textwidth]{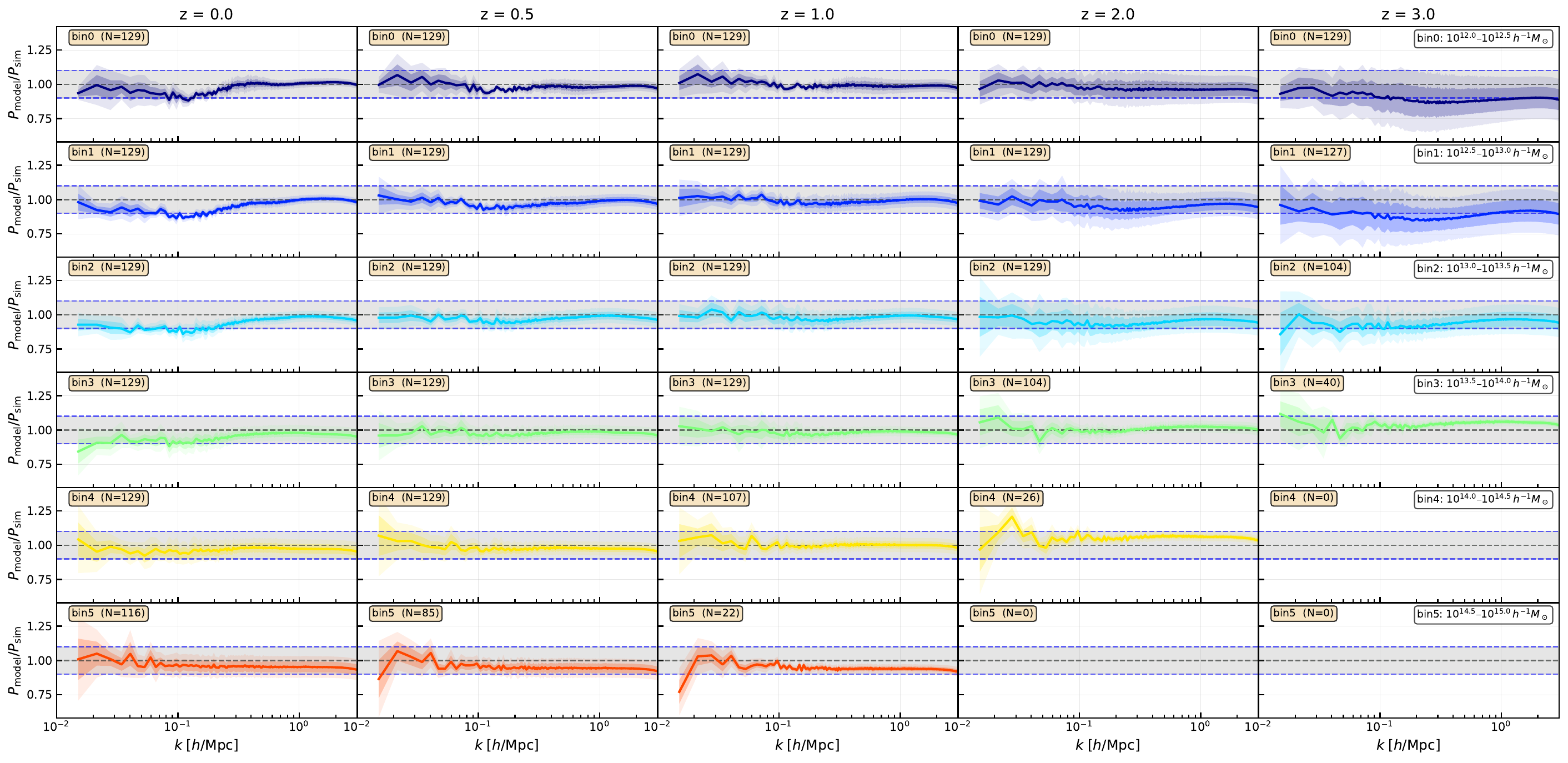}
    \caption{{Same as Figure~\ref{fig:HEDRA_Phm_performance}, but for the halo auto-power spectrum $P_{\rm hh}(k|m,m)$.}}
    \label{fig:HEDRA_Phh_performance}
\end{figure*}

The full-cosmology performance of HEDRA for the halo auto-power spectrum is shown in Figure~\ref{fig:HEDRA_Phh_performance}. For each redshift and mass bin, we show the mean ratio over all valid measurements across \textsc{KUN} cosmologies, together with the corresponding $1\sigma$ and $2\sigma$ scatter bands. At $z\leq1$, the mean curve shows $\approx10\%$ accuracy. The largest deviation occurs at $z=0$ on scales close to the transition scale, consistent with the behavior seen in Figure~\ref{fig:HEDRA_Phh_illustration}. 
The large-scale deviation and scatter indicate the uncertainties in $b_{\rm hh}(m)$, while the small-scale deviation and scatter indicate those in $\bar{n}(m)$. At $z=2$ and $3$, the mean deviations and scatter increase as the halo auto-power spectra become increasingly dominated by shot noise and the mass-function prediction becomes less accurate. Since the halo component becomes subdominant at $z=2$--$3$, these inaccuracies in the modeling of $P_{\rm hh}$ have only a limited impact on the predictions of $P_{\rm mm}$ and $P_{\rm hm}$, as shown in Section~\ref{sec:illustration}. We discuss some possible directions for improving $P_{\rm hh}$ modeling in Section~\ref{sec:nonlinear_bias}. 

The halo--halo power spectrum provides information complementary to that in $P_{\rm mm}$, as it directly reflects the halo bias and the halo mass function, and thus offers a useful sanity check of our ingredient modeling. Further insight into halo formation and evolution, and more accurate predictions of the ingredients, would be valuable for improving HEDRA.

\section{Discussion}
\label{sec:discussion}

\subsection{Comparison beyond KUN cosmologies}
\begin{figure*}[htbp]
	\includegraphics[width=\textwidth]{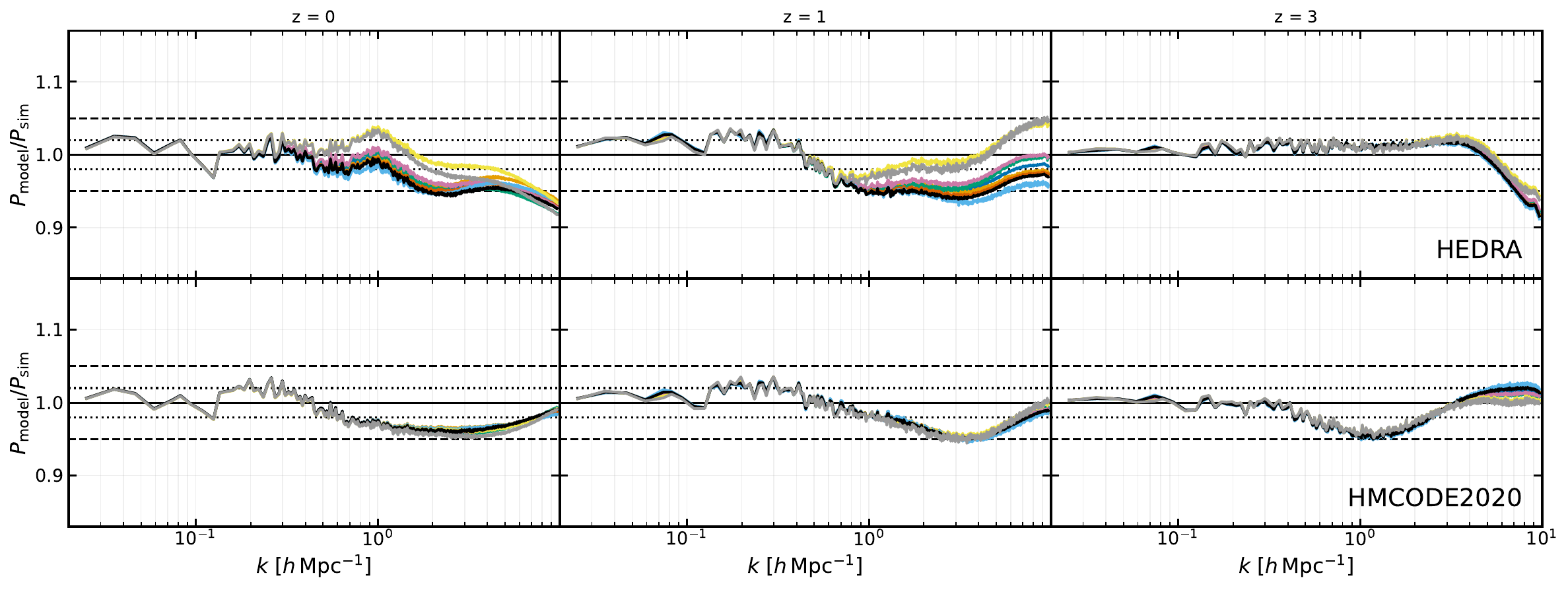}
    \caption{{Ratio of the model predictions to the measured matter power spectrum for nine dynamical dark energy N-body simulations at $z=0$, 1, and 3 (columns). The simulations sample the post-DESI parameter space (see Z. Chen et al.~\cite{Chen2025CSSTemu3} for details). Different colours denote different cosmologies. The top row shows HEDRA and the bottom row for HMCODE2020. Dotted and dashed lines mark $2\%$ and $\pm5\%$, respectively.}}
    \label{fig:HEDRA_dde}
\end{figure*}

To test the predictive performance of HEDRA beyond its calibration domain, we compare its predictions with nine dynamical dark energy simulations sampling the post-DESI parameter space described by Z. Chen et al.~\cite{Chen2025CSSTemu3}. These simulations were not used to calibrate the model parameters or select its prescriptions, and HEDRA is applied without further adjustment. Figure~\ref{fig:HEDRA_dde} shows the ratios of the predicted to the simulated matter power spectra at $z=0$, $1$, and $3$. The corresponding HMCODE2020 results are included for comparison.

In general, HEDRA maintains approximately $5\%$ accuracy in these cosmologies, comparable to its performance within the KUN parameter space. At $z=3$, its deviations are only about $2\%$ for $k<5\kmpch$, whereas HMCODE2020 shows a deviation of approximately $5\%$ around $k\sim1\kmpch$. This modest advantage at high redshift is consistent with the results presented in Section~\ref{sec:illustration}. At lower redshifts, both models achieve approximately $2\%$ accuracy for $k<1\kmpch$, while deviations of around $5\%$ appear at smaller scales.

A notable difference between the two models is the cosmology dependence of their residuals. The HEDRA residuals vary among the nine cosmologies, whereas those of HMCODE2020 are nearly identical. Since these cosmologies differ only in $w_0$ and $w_a$, this variation suggests that the current HEDRA prescriptions do not fully capture the dependence of nonlinear clustering on dynamical dark energy. A similar dependence was also observed in the \textsc{KUN} comparisons in Section~\ref{sec:illustration}. Nevertheless, without further parameter adjustment, HEDRA retains a comparable level of accuracy beyond its calibration domain, supporting its applicability to the wider cosmological parameter space.

\subsection{Uncertainty from ingredients}
\label{sec:discussion_1}
In the first row of Figure~\ref{fig:HEDRA_comparison}, HEDRA shows an overprediction of about $5-10\%$ for some cosmologies over the range \(1<k/[\kmpch]<5\). This effect is particularly pronounced at \(z=0\) and 0.5. The color coding in Figure~\ref{fig:HEDRA_comparison} indicates that these cosmologies typically have \(w(a\rightarrow0)>-1\). These cosmologies usually have significantly different structure formation pathways. We also note that this overprediction lies in the one-halo-dominated regime of HEDRA, so we begin by examining the ingredients associated with the one-halo computation.

\begin{figure*}[htbp]
	\includegraphics[width=\textwidth]{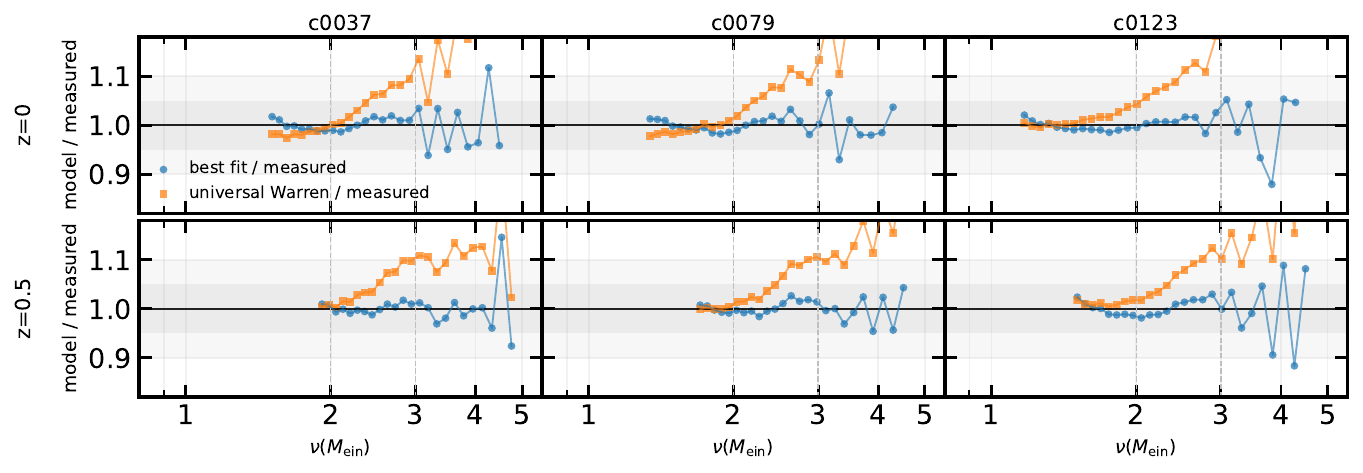}
    \caption{{Ratios of the fitted HMFs to the measured HMFs for three representative cosmologies, c0037, c0079, and c0123. The upper and lower panels show the results at \(z=0\) and \(z=0.5\), respectively. The blue and orange curves correspond to the universal HMF and the individually fitted HMF, respectively. The dark and light shaded regions indicate deviations of \(5\%\) and \(10\%\), respectively.}}
    \label{fig:HEDRA_modifiedHMF}
\end{figure*}

We select three representative cosmologies, c0037, c0079, and c0123, all with $w(a\rightarrow0)>-1$. Their predicted matter power spectra exceed the simulation results by about $10\%$ over $1<k/[\kmpch]<5$ at $z=0$ and $0.5$. We compare the HMF measured in simulations for these three cosmologies with the fitting formula used in Section~\ref{sec:ingredients}, as shown in Figure~\ref{fig:HEDRA_modifiedHMF}. For these cosmologies, the universal HMF agrees with the measurements to within $10\%$ for $\nu\lesssim3$, but overpredicts the abundance by about $20\%$ at higher $\nu$. Paper~I \cite{HEDRAI} showed that defining halo catalog and their matching mass using the depletion radius makes the corresponding HMF more universal, but it also noted that the universality worsens at high $\nu$. This is one source of systematic error in the ingredients modeling of HEDRA.

For \(w(a\rightarrow0)>-1\) cosmologies, early structure formation is usually suppressed by relatively high dark energy density compared to the \(w(a\rightarrow0)=-1\) model. Consequently, the same halo mass corresponds to a larger \(\nu\) in these cosmologies, which in turn amplifies the systematic error in the HMF. The overprediction of the HMF propagates into the calculation of \(P_{\rm mm}\) as an overestimate of the one-halo term. By contrast, the total power spectrum is less affected on large scales because changes in the halo contribution are compensated by the unresolved component through the local mass conservation constraint.

\begin{figure*}[htbp]
	\includegraphics[width=\textwidth]{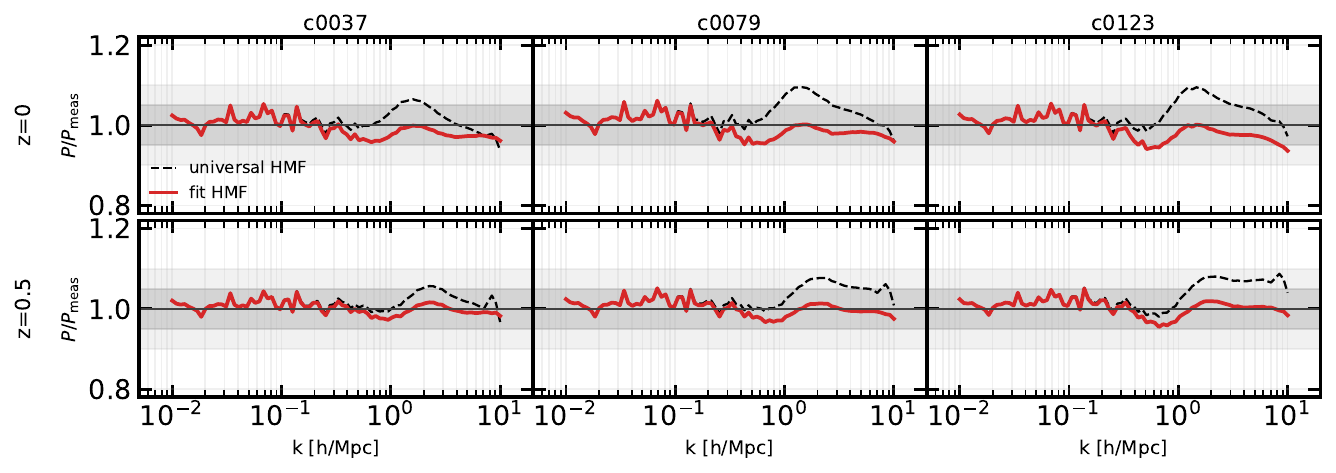}
    \caption{{Comparison of the HEDRA predictions with the simulated matter power spectra for three representative cosmologies. The red curves show the predictions obtained using the HMF corrected by individual fits, while the black dashed curves show the results obtained using the universal HMF. The dark and light shaded regions indicate deviations of $5\%$ and $10\%$, respectively.}}
    \label{fig:HEDRA_modifiedPmm}
\end{figure*}

We now fit the HMF for each snapshot of these three cosmologies separately using Equation~\ref{eq:MF_DHM}, so that the HMF error for each snapshot is kept within $5\%$, as shown in Figure~\ref{fig:HEDRA_modifiedHMF}. We then use these individually fitted HMFs to recompute \(P_{\rm mm}\), as shown in Figure~\ref{fig:HEDRA_modifiedPmm}. After correcting the systematic error in the HMF, the overprediction over the range \(1<k/[\kmpch]<5\) is greatly reduced. For all cases, the corrected \(P_{\rm mm}\) reaches an accuracy better than $5\%$. Thus, we conclude that the $\sim5-10\%$ deviation in the range \(1<k/[\kmpch]<5\) is mainly attributable to the systematic error in the HMF for \(w(a\rightarrow0)>-1\) cosmologies, which then propagates into the \(P_{\rm mm}\) computation. 

This analysis demonstrates how inaccuracies in halo ingredients propagate into clustering predictions and how their physical interpretation helps identify the source of the residuals. More accurate descriptions of halo properties across cosmologies may provide a direct route to improving HEDRA.

\subsection{Large-scale limit of halo model}
\label{sec:Large-scale limit}
In the large-scale limit, $k\rightarrow0$, the matter power spectrum should vanish. However, this condition is not satisfied in the vanilla halo model. In the large-scale limit, the two-halo term $P_{\rm L}(k)\rightarrow 0$, while the one-halo term
\begin{equation}
    P^{\rm 1h}(k\rightarrow0)=\int dm\frac{\bar{n}(m)}{\bar{\rho}^2}m^2=\mathrm{const},
\end{equation}
so that the total power spectrum converges to a positive constant, contradicting the mass conservation law. There are various solutions to this issue within the halo model. Here, we present a perspective based on halo exclusion for understanding the large-scale limit.

Recall that the large-scale limit of the halo--halo exclusion correction is
\begin{align}
    P_{\rm hh}^{\rm exc}(k\rightarrow0|m,m')&=4\pi\int_0^{R_{\rm ex}}r^2{\rm d}r[1+B_{\rm hh}(m,m')\hat{\xi}(r)]\nonumber\\
    &=V(R_{\rm ex})[\overline{1+B_{\rm hh}(m,m')\hat{\xi}(r)}],
\end{align}
where $V(R_{\rm ex}) =4\pi R_{\rm ex}^3/3$ is the volume of the exclusion sphere for halos of masses $m$ and $m'$. This term is difficult to interpret, because the halo-halo correlation $[\overline{1+B_{\rm hh}(m,m')\hat{\xi}(r)}]$ within the exclusion volume involves extrapolating the halo--halo correlation from outside the exclusion region to smaller separations, where distinct halo pairs are absent. Its physical interpretation is therefore less direct. To interpret this excluded contribution, we consider an idealized picture in which the missing halo pairs are associated with progenitors that have merged into the present host. Under this interpretation the last term can be rewritten as
\begin{equation}
    V(R_{\rm ex})[\overline{1+B_{\rm hh}(m,M)\hat{\xi}(r)}]=\frac{\bar{N}_{\rm pg}(m|M)}{\bar{n}(m)},
\end{equation}
where $\bar N_{\rm pg}(m|M)\,\ud m$ is the mean number of such progenitors that would occupy the mass interval $[m,m+\ud m]$ at the present epoch had they not merged with the host. Therefore, the halo-halo power spectra are
\begin{align}
P_{\rm hh}(k\rightarrow0|m,M)&=\frac{\delta^{\rm D}(m-M)}{\bar{n}(m)}-\frac{\bar{N}_{\rm pg}(m|M)}{\bar{n}(m)},
\end{align}
which means, in general, the halo-halo power spectra do not converge to 0 at $k\rightarrow0$ due to the intrinsic stochasticity of discrete tracers and exclusion.

What about the continuous matter field? In principle, the halo-matter power spectrum $P_{\rm hm}(k|M)$ is expected to vanish at $k\rightarrow0$. But how is this limit reached? In the large-scale limit, it converges to
\begin{align}
P_{\rm hm}(k|M)&=\frac{M}{\bar{\rho}}+0-\int_0^{M}\frac{m\bar{n}(m)}{\bar{\rho}}\frac{\bar{N}_{\rm pg}(m|M)}{\bar{n}(m)}{\rm d}m \nonumber\\
&= \frac{M}{\bar{\rho}}+0-\frac{1}{\bar{\rho}}\int_0^{M}m\bar{N}_{\rm pg}(m|M){\rm d}m.
\end{align}
The last integral gives the total mass contributed by the progenitors. If the large-scale limit goes to 0, this implies that the entire halo mass $M$ is supplied by its progenitors. This is a highly idealized case, because in simulations we know that halos grow not only through mergers but also through diffuse accretion. Including the unresolved contribution extends this interpretation to halo growth through both mergers and diffuse accretion. Following the formula for $P_{\rm hm}(k|M)$, the large-scale limit becomes
\begin{align}
    P_{\rm hm}(k|M)&=\frac{M}{\bar{\rho}}-\frac{1}{\bar{\rho}}\int_0^{M}m\bar{N}_{\rm pg}(m|M){\rm d}m\nonumber\\
    &-\frac{1}{\bar{\rho}}\rho_{\rm unr}V(R),
\end{align}
where $\rho_{\rm unr}$ and $V(R)$ in the last term are the density of unresolved matter and the exclusion volume of a halo with the radius $R$, respectively. In this picture, the large-scale limit goes to 0 if the halo mass equals the sum of the progenitor contribution and the diffuse accretion. The large-scale limit of matter-matter power spectrum can be interpreted in a similar way.

Even though the large-scale limit can be explained within the halo-model framework, the exact cancellation of the one-halo term and the exclusion correction depends sensitively on the modeling of the ingredients. As shown in~\ref{app:emulator} (Figure~\ref{fig:HEDRA_emulators}), HEDRA leaves a sub-per cent residual bias on large scales at $z\leq1$ in the $P_{\rm mm}$
prediction, arising from the mismatch between the large-scale limits of the one-halo term and the exclusion correction. In the present version of HEDRA, most of the ingredients are not derived from first principles but calibrated from simulations, so we do not expect HEDRA to reproduce the compensation of the one-halo term and the exclusion correction exactly. A self-consistent answer to this question may require higher-order perturbation theory and a nonlinear bias model, which is beyond the scope of this work.

\subsection{Non-linear bias}
\label{sec:nonlinear_bias}
The halo--halo power spectrum $P_{\rm hh}(k)$ is a central ingredient of halo-model calculations. Our $P_{\rm hh}$ model combines the self-similar quasi-linear behavior with
the halo-exclusion correction introduced above. For comparison, A. J. Mead and L. Verde~\cite{Mead2021nonlinearbias} model $P_{\rm hh}$ as
\begin{align}
    P_{\rm hh}(k|m_1,m_2)&=b(m_1)b(m_2)P_{\rm lin}(k)\nonumber\\
    &\times[1+\beta_{\rm NL}(k,m_1,m_2)],
\end{align}
and absorb the nonlinear effects into a scale-dependent nonlinear
bias $\beta_{\rm NL}$. In our framework, departures from the linear-bias prediction are described by the unit halo power spectrum and halo exclusion, providing a physical interpretation of the scale dependence encoded in $\beta_{\rm NL}$. A. J. Mead and L. Verde~\cite{Mead2021nonlinearbias} further show that incorporating $\beta_{\rm NL}$ into the halo-model calculation significantly improves its accuracy, consistent with the improvement achieved by HEDRA.

This comparison also motivates a closer examination of the origin of the self-similar power law and whether it can be derived from higher-order perturbation theory. The cosmology- and redshift-dependent residuals in $P_{\rm hh}$ shown in Figure~\ref{fig:HEDRA_Phh_performance} indicate that the universal power law serves only as a convenient approximation. The residual modeling uncertainties in $P_{\rm hh}$ may be masked by the one-halo term in $P_{\rm hm}$ and $P_{\rm mm}$ predictions. Finally, the current $P_{\rm hh}$ modeling involves two Fourier transforms, whose potential numerical artifacts may also degrade the model performance.

A first-principles derivation of $P_{\rm hh}^{\rm 2h}$ would also help clarify the large-scale limit discussed in the previous subsection. Such a model should account for the compensation conditions discussed in Section~\ref{sec:Large-scale limit}, including the contribution of the extrapolated correlation function within the exclusion region to the $k\rightarrow0$ limit. Moreover, a nonlinear bias derived from first principles would enable a more predictive model for $P_{\rm hh}$, encompassing both the auto- and cross-halo power spectra.

\section{Summary}
\label{sec:summary}
In this work, we develop HEDRA, a physically motivated halo model based on the depletion radius. Building on the depletion-radius halo properties calibrated in Paper~I \cite{HEDRAI}, we construct a unified framework for predicting the matter--matter, halo--matter, and halo auto-power spectra. HEDRA performs well across the broad cosmological parameter space spanned by the KUN simulations and covers a wide range of redshifts and scales. 

Beyond the standard halo-model framework, HEDRA decomposes the matter field into halo and non-halo unresolved components. For the halo component, it retains the conventional one-halo and two-halo decomposition while replacing the standard halo ingredients with properties measured for depletion-radius halos. As a physically motivated halo boundary, the depletion radius provides a self-consistent treatment of both the density-profile transition and halo exclusion, leading to substantial improvements in the transition regime. HEDRA also incorporates diffuse matter and other non-halo structures through an unresolved component whose clustering is modeled using perturbation theory. This component enforces the required
large-scale mass normalization and improves the clustering prediction at high redshift. HEDRA further includes an effective subhalo correction, which improves the matter-power-spectrum prediction on scales $1<k/[\kmpch]<10$. 

Without introducing any unphysical corrections, HEDRA achieves a root-mean-square (RMS) error of $2.40\%$ against the KUN simulations over $z=0$--$3$ and $10^{-2}<k/[\kmpch]<10$, comparable to the $2.57\%$ obtained with HMCODE2020 and smaller than the errors of the earlier HALOFIT and HMCODE versions considered here. HEDRA shows slightly less scatter in its residuals relative to the simulations than HMCODE2020 on intermediate scales, whereas HMCODE is more accurate on small scales. At higher redshifts, HEDRA slightly outperforms HMCODE2020 overall. Applied without further adjustment to nine independent dynamical dark energy cosmologies sampling the post-DESI parameter space, HEDRA maintains comparable accuracy to its performance within
the KUN parameter space.

Within a unified framework, HEDRA can predict $P_{\rm hh}$, $P_{\rm hm}$, and $P_{\rm mm}$ for a specified cosmology, redshift, and halo mass, whereas none of the other analytic models considered here provides all predictions simultaneously. Over the halo-mass range $10^{12}$--$10^{15}\,\msunh$, HEDRA predicts $P_{\rm hm}$ to approximately $10\%$ accuracy for $z\leq3$, while the mean $P_{\rm hh}$ predictions across cosmologies achieve approximately $10\%$ accuracy for $z\leq1$. The remaining cosmology- and redshift-dependent residuals identify directions for improving the halo ingredients and effective prescriptions.

We identify a class of cosmology-dependent residuals in \(P_{\rm mm}\) that arise primarily from inaccuracies in the universal HMF prescription. Replacing it with individually fitted HMFs substantially reduces these deviations, demonstrating how uncertainties in the physical ingredients propagate into clustering predictions. Improving the modeling of depletion-radius halo properties therefore provides a direct route to further refining HEDRA.

Although current analytic models are not yet as accurate as the most precise emulators available, they complement and can help to improve emulators in fundamental ways. For  example, Z. Chen et al.~\cite{Chen2025CSSTemu1} showed that more accurate prior predictions of the power spectrum can improve emulator accuracy. HEDRA offers both such predictions and a physical framework for interpreting how halo properties shape matter clustering.

Because HEDRA is built from physically motivated ingredients, it can be extended to a broad range of density-field statistics and to the statistical modeling of tracers associated with halos. Such extensions are difficult to achieve with models that rely on additional ad hoc corrections. Here, we have demonstrated HEDRA's ability to predict two-point statistics. The framework can be further extended to higher-order statistics and halo-associated tracers, including galaxies, the Ly$\alpha$ forest, and gas. Its physical basis also enables HEDRA to be extended to reconstruct the three-dimensional matter density field from a halo or galaxy catalog. These extensions will be explored in future work.

\Acknowledgements{We thank Zuhui Fan, Ji Yao, and Pengjie Zhang for helpful discussions. This work is supported by the National Key R\&D Program of China (2023YFA1607800, 2023YFA1607801),  NSFC (12595312), China Manned Space Program (CMS-CSST-2025-A04), 111 project (No.\ B20019) and the Office of Science and Technology, Shanghai Municipal Government (grant Nos. 24DX1400100, ZJ2023-ZD-001). The Jiutian simulations were supported by China Manned Space Project (No.\ CMS-CSST-2021-A03). The computations for this work were performed on the \textsc{Gravity} supercomputer at the Department of Astronomy, Shanghai Jiao Tong University. The authors acknowledge the use of ChatGPT (OpenAI), Claude (Anthropic), and Kimi (Moonshot AI) for literature searches, drafting assistance, language editing, and programming assistance during the preparation of this manuscript. All scientific content, analyses, and conclusions are the authors' own, and the authors take full responsibility for the manuscript.}

\InterestConflict{The authors declare that they have no conflict of interest.}

\begin{appendix}

\section{Derivation of the subhalo power spectrum}
\label{app:subhalo_term}

Here we derive the subhalo contribution to the matter power spectrum, following the formalism of R. K. Sheth and B. Jain~\cite{Sheth2003Substructure}. Consider a host halo of total mass $M$ containing subhalos of masses $m_i$ centered at positions $\mathbf{x}_i$. Its density field is
\begin{equation}
    \rho_{\rm H}(\mathbf{x})
    =\rho_{\rm s}(\mathbf{x})
    +\sum_i\rho_i(\mathbf{x}-\mathbf{x}_i),
\end{equation}
where $\rho_{\rm s}$ describes the smoothly distributed component and $\rho_i$ is the internal density profile of the $i$th subhalo. Their masses satisfy
\begin{align}
    M&=M_{\rm s}+\sum_i m_i,\\
    M_{\rm s}&=\int\ud^3\mathbf{x}\,\rho_{\rm s}(\mathbf{x}),\\
    m_i&=\int\ud^3\mathbf{x}\,\rho_i(\mathbf{x}).
\end{align}

We first calculate the pair-density contribution from a single host,
\begin{equation}
    C(\mathbf{r}|M)
    =\frac{1}{\bar{\rho}^2}
    \left\langle
    \int\ud^3\mathbf{x}\,
    \rho_{\rm H}(\mathbf{x})
    \rho_{\rm H}(\mathbf{x}+\mathbf{r})
    \right\rangle,
\end{equation}
where the average is over subhalo positions. Unlike the dimensionless matter correlation function, $C$ has dimensions of volume; the one-halo contribution to the matter correlation function is obtained by integrating $C$ over the host number density. Assuming statistical isotropy, we write $C(\mathbf{r}|M)=C(r|M)$ and decompose it as
\begin{align}
    C(r|M)
    &=C_{\rm ss}(r)
    +2\sum_i C_{\rm si}(r)\\
    &+\sum_i\sum_{j\ne i}C_{\rm ij}(r)
    +\sum_i C_{\rm ii}(r).
\end{align}

For convenience, define the profile correlation
\begin{align}
    [f*g](\mathbf{r})
    \equiv
    \int\ud^3\mathbf{x}\,
    f(\mathbf{x})g(\mathbf{x}+\mathbf{r}).
\end{align}
The smooth and subhalo self terms are then
\begin{align}
    C_{\rm ss}(r)
    =\frac{[\rho_{\rm s}*\rho_{\rm s}](r)}
    {\bar{\rho}^2},\\
    C_{\rm ii}(r)
    =\frac{[\rho_i*\rho_i](r)}
    {\bar{\rho}^2}.
\end{align}

We assume that subhalo centers independently trace the smooth component, with normalized probability density
\begin{equation}
    p(\mathbf{x})
    =\frac{\rho_{\rm s}(\mathbf{x})}{M_{\rm s}}.
\end{equation}
Since subhalos are much smaller than their hosts, we treat them as point masses when evaluating the cross terms,
\begin{equation}
    \rho_i(\mathbf{x}-\mathbf{x}_i)
    \simeq m_i\delta^{\rm D}(\mathbf{x}-\mathbf{x}_i).
\end{equation}
Their finite internal profiles are retained in the self terms $C_{\rm ii}$. Averaging the cross terms over subhalo positions gives
\begin{align}
    C_{\rm si}(r)
    &\simeq
    \frac{m_i}{M_{\rm s}}C_{\rm ss}(r),\\
    C_{\rm ij}(r)
    &\simeq
    \frac{m_i m_j}{M_{\rm s}^2}C_{\rm ss}(r),
    \qquad i\ne j.
\end{align}
Consequently,
\begin{align}
    C(r|M)&\simeq
    \left[
    1+2\sum_i\frac{m_i}{M_{\rm s}}
    +\sum_i\sum_{j\ne i}\frac{m_i m_j}{M_{\rm s}^2}
    \right]C_{\rm ss}(r)\\
    &+\sum_i C_{\rm ii}(r).
\end{align}

Let $\rho(r|M)$ denote the smooth total halo profile used in the main text, normalized to mass $M$. Under the same spatial-distribution approximation,
\begin{equation}
    \rho_{\rm s}(r)\simeq\frac{M_{\rm s}}{M}\rho(r|M).
\end{equation}
Using $M=M_{\rm s}+\sum_i m_i$, we obtain
\begin{align}
    C(r|M)
    &\simeq
    \frac{1}{\bar{\rho}^2}
    \left[1-\sum_i\left(\frac{m_i}{M}\right)^2\right]
    [\rho*\rho](r|M)
    \nonumber\\
    &\quad+
    \frac{1}{\bar{\rho}^2}
    \sum_i[\rho_i*\rho_i](r).
\end{align}

Fourier transforming and integrating over the host population gives the following contribution from pairs within the same host:
\begin{align}
    &\int_{M_{\rm min}}^{M_{\rm max}}\ud M\,\bar n(M)
    \left[1-\epsilon_{\rm sub}(M)\right]
    \frac{U^2(k|M)}{\bar{\rho}^2}
    \nonumber\\
    &\quad+
    \int_{M_{\rm min}}^{M_{\rm max}}\ud M\,\bar n(M)
    \int_{M_{\rm sub\_min}}^M\ud m\,
    \bar n_{\rm sub}(m|M)
    \frac{U_{\rm sub}^2(k|m)}{\bar{\rho}^2}.
\end{align}
where
\begin{equation}
    \epsilon_{\rm sub}(M)
    \equiv
    \int_{M_{\rm sub\_min}}^M\ud m\,
    \bar n_{\rm sub}(m|M)
    \left(\frac{m}{M}\right)^2.
\end{equation}
Here $\bar n_{\rm sub}(m|M)\,\ud m$ is the mean number of subhalos in the mass interval $[m,m+\ud m]$ within a host of mass $M$. The functions $U(k|M)$ and $U_{\rm sub}(k|m)$ are the Fourier transforms of the total halo profile and the internal subhalo profile, respectively.

When subhalos are individually much less massive than their hosts and contain only a small fraction of the host mass, $\epsilon_{\rm sub}\ll1$. Neglecting this correction, the first term reduces to $P_{\rm mm}^{\rm 1h}$, while the second gives the effective subhalo correction $P_{\rm mm}^{\rm sub}$ adopted in Equation~\ref{eq:subhalo_term}.

For the halo--matter cross spectrum, the same assumptions imply that the mean density contributed by subhalos around the host center is
\begin{equation}
    \left\langle
    \sum_i\rho_i(\mathbf{x}-\mathbf{x}_i)
    \right\rangle
    \simeq
    \sum_i m_i p(\mathbf{x})
    =f_{\rm sub}\rho(\mathbf{x}|M),
\end{equation}
where
\begin{equation}
    f_{\rm sub}
    =\frac{1}{M}
    \int_{M_{\rm sub\_min}}^M\ud m\,
    m\,\bar n_{\rm sub}(m|M).
\end{equation}
The subhalo contribution to the host-centered cross spectrum is therefore
\begin{equation}
    P_{\rm hm}^{\rm sub}(k|M)
    \simeq
    f_{\rm sub}\frac{U(k|M)}{\bar{\rho}}.
\end{equation}
The smooth component contributes
$(1-f_{\rm sub})U(k|M)/\bar{\rho}$, so their sum is the
one-halo term $U(k|M)/\bar{\rho}$ already included in the main model.
We therefore do not add a separate subhalo correction to
$P_{\rm hm}$ under these approximations.

\section{Emulator comparison}
\label{app:emulator}
To validate our model, we compare HEDRA predictions with those of different emulators. We choose CSSTemu~\cite{Chen2025CSSTemu1,Chen2025CSSTemu2,Chen2025CSSTemu3}, BACCO~\cite{BACCO1,BACCO2}, and EE2~\cite{EuclidEmu2021} to produce the non-linear matter power spectra. They are state-of-the-art and widely used emulators that are constructed using different schemes.

CSSTemu is constructed based on the KUN simulation suite, with the parameter range shown in Equation~\ref{eq:parameter_range}. It emulates the ratio of the smoothed power spectra measured from KUN simulations to the nonlinear model predictions. The quoted uncertainty is $1\%$ at $k\leq10 \kmpch$ for $z\leq2.0$.

BACCO is built from three high-resolution simulations within the BACCO simulation suite of $N = 4320^3$ particles in an $L=1.44h^{-1}{\rm Gpc}$ box for three cosmological models. The authors then generate an additional 800 rescaled simulations using the cosmology-rescaling technique to cover a broad parameter range and proceed to construct the power spectrum emulator using a neural network. Across its calibrated cosmological parameter range, the quoted accuracy is $3\%$ for $k<k_{\rm max}=5\kmpch$.

EE2 is built from 300 simulations, each with $N=3000^3$ particles in an $L=1.0h^{-1}{\rm Gpc}$ box with mass resolution of $3\times10^9\msunh$. The ranges of most parameters of EE2 are close to those of CSSTemu. Unlike CSSTemu, EE2 emulates the ratio of the measured power spectrum to the linear prediction. The quoted uncertainty is $1\%$ for $k < 5 \kmpch$ and $2\%$ for $5\kmpch<k< k_{\rm max,EE2} = 9.41\kmpch$.

\begin{figure*}[htbp]
	\includegraphics[width=\textwidth]{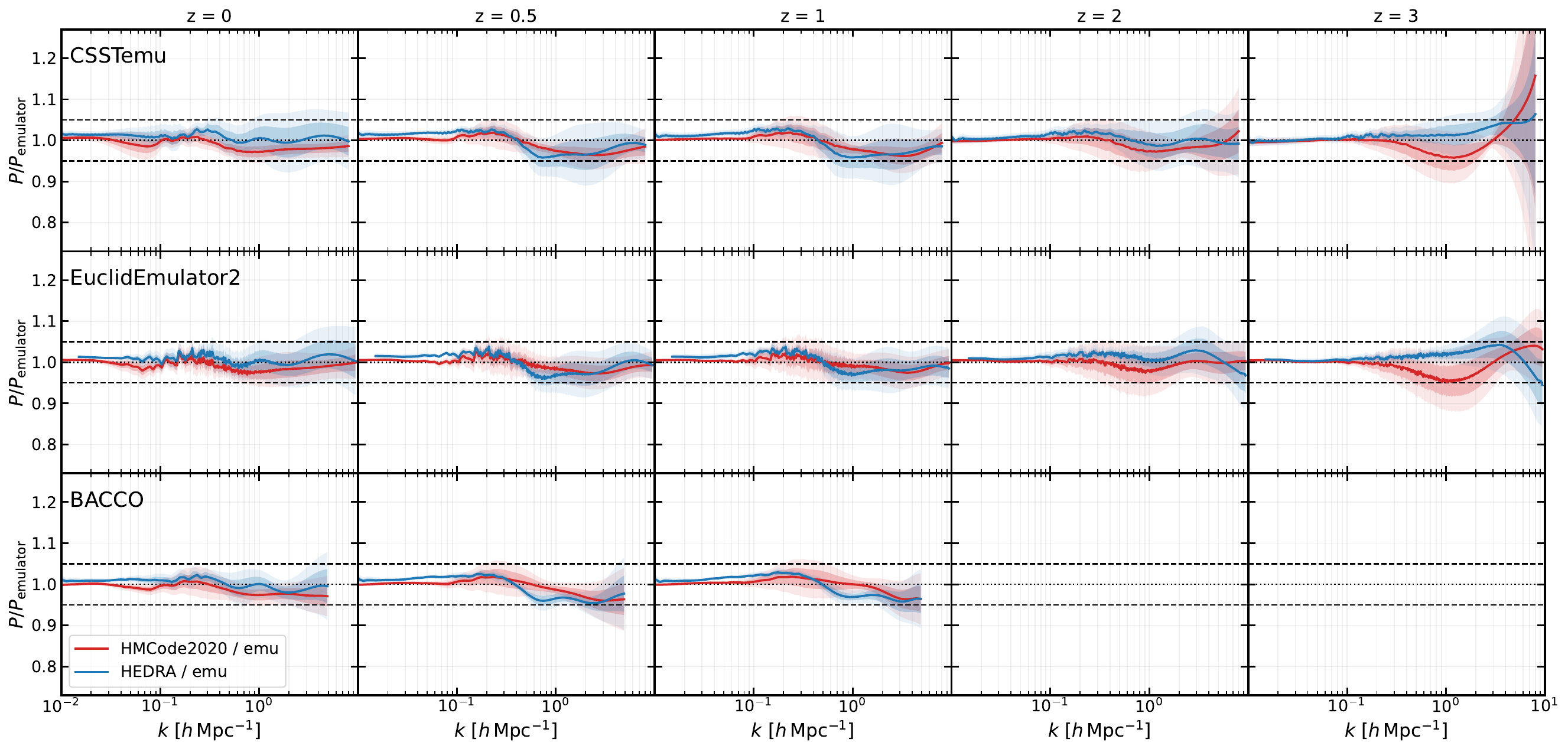}
    \caption{{Comparison of HEDRA and HMCODE2020 with the CSSTemu, EE2, and BACCO emulators. The blue (red) curves show the ratios of the HEDRA (HMCODE202) predictions to those from the corresponding emulators. The inner and outer colored bands indicate the \(1\sigma\) and \(2\sigma\) scatter around the mean, respectively, obtained from 100 randomly selected cosmologies within the parameter range of each emulator. From left to right, the panels correspond to \(z=0\), \(0.5\), \(1\), \(2\), and \(3\). Since the BACCO emulator is valid only up to \(z=1.5\), its results are not shown in the two rightmost panels.}}
    \label{fig:HEDRA_emulators}
\end{figure*}

We compare HEDRA against several of these emulators, as shown in Figure~\ref{fig:HEDRA_emulators}. For reference, we also include the corresponding comparison for HMCODE2020. The figure displays the mean ratio and the 1- and 2-$\sigma$ bands of the analytic models relative to CSSTemu, EE2, and BACCO. Since BACCO only extends to \(z=1.5\), no BACCO results are shown at \(z=2\) and \(z=3\). Although these emulators are constructed using different methodologies and cover different regions of parameter space, and therefore do not always agree perfectly with one another, they still provide a useful benchmark for identifying key features of the analytic models.

On large scales, both HEDRA and HMCODE agree well with all emulators, as the power spectrum is accurately described by perturbation theory in this regime. Over the intermediate range $0.1<k/[\kmpch]<1$, the mean ratios of both models remain within $5\%$ of unity. In this regime, HMCODE exhibits a larger scatter than HEDRA, with the 2-$\sigma$ band increasing to roughly $3–5\%$ as redshift increases, whereas the corresponding scatter for HEDRA is only about $1–2\%$. The main limitation of HEDRA in this regime is a bias of nearly $5\%$ around $k \sim 1\kmpch$, which is consistent with the transition-scale residuals seen in the KUN comparisons. At smaller scales, both HEDRA and HMCODE show deviations of varying severity. Overall, HEDRA has a larger scatter, reaching about $5-10\%$. At high redshift, HMCODE2020 exhibits deviations exceeding $10\%$. Both models deviate by more than $10\%$ at the smallest scales. These cross-checks give us an alternative view of the potential systematic errors in HEDRA.

\section{Tests of unresolved clustering prescriptions}
\label{app:ingredients_unresolved}

\begin{figure*}[htbp]
    \includegraphics[width=\textwidth]{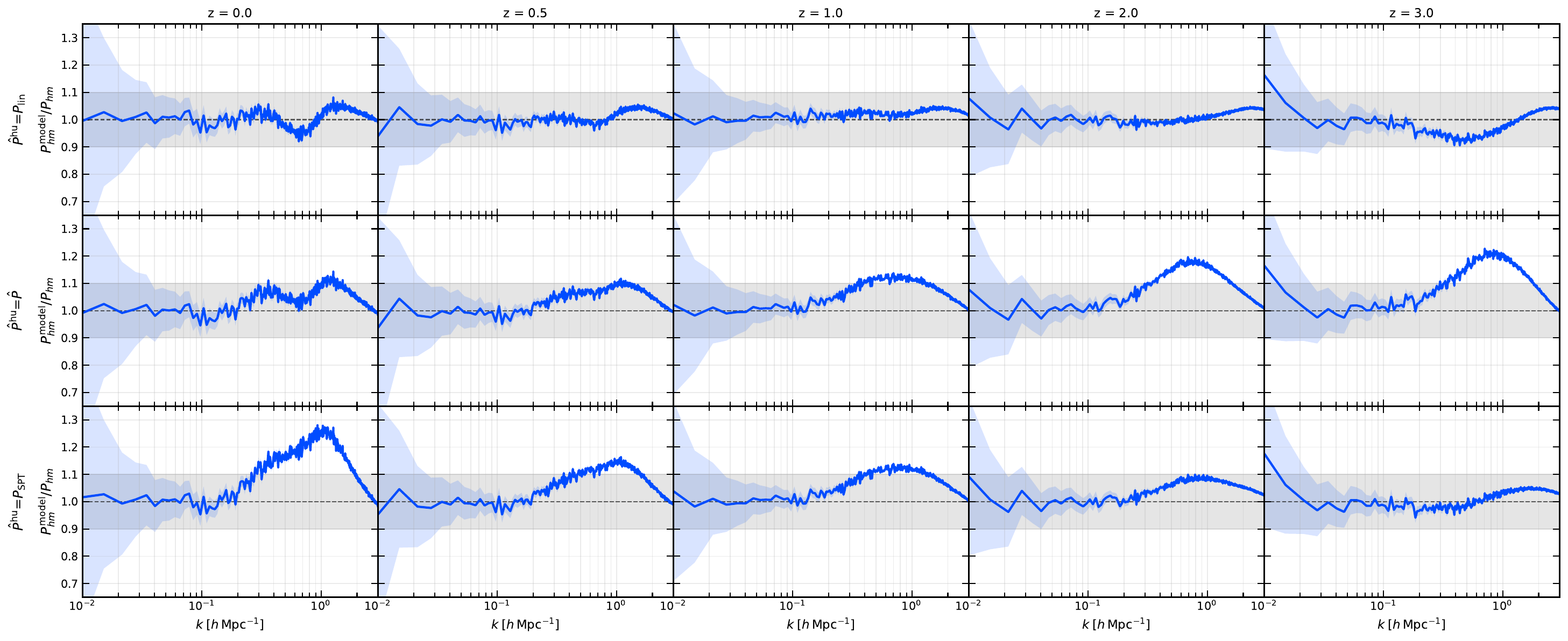}
    \caption{Ratios of the predicted halo--matter power spectrum to the simulation measurement for the Planck 2018 cosmology and the halo-mass bin $10^{12.5}$--$10^{13}\,\msunh$. Different rows show the three prescriptions for $\hat{P}^{\rm hu}(k)$, while different columns correspond to the redshifts indicated. The colored by bands indicate the uncertainty of the power spectrum measurement.}
    \label{fig:Phu_test}
\end{figure*}

We test three prescriptions for $\hat{P}^{\rm hu}(k)$: the linear power spectrum $P_{\rm lin}(k)$, the unit halo power spectrum $\hat{P}(k)$, and the one-loop power spectrum $P_{\rm SPT}(k)$. For the Planck 2018 cosmology, we compute $P_{\rm hm}$ for the halo-mass bin $10^{12.5}$--$10^{13}\,\msunh$ using Equation~\ref{eq:Phm_HEDRA} and compare the predictions with the simulation measurements, as shown in Figure~\ref{fig:Phu_test}.

The $P_{\rm lin}(k)$ prescription provides the best overall performance. The $\hat{P}(k)$ prescription gives results similar to those obtained with $P_{\rm lin}(k)$ at low redshift, but overestimates the power around $k\sim1\kmpch$ at high redshift. The $P_{\rm SPT}(k)$ prescription substantially overestimates the power around $k\sim1\kmpch$ at low redshift, although this excess decreases towards higher redshift. At $z=3$, it provides the best agreement over $0.1\lesssim k/[\kmpch]\lesssim1$. Considering the results across all redshifts, we adopt $P_{\rm lin}(k)$ for $\hat{P}^{\rm hu}(k)$ and the corresponding linear correlation function for $\hat{\xi}^{\rm hu}(r)$. This common prescription is an effective approximation, since the clustering of unresolved matter around halos may depend on cosmology, redshift, and halo mass.

\begin{figure*}[htbp]
    \includegraphics[width=\textwidth]{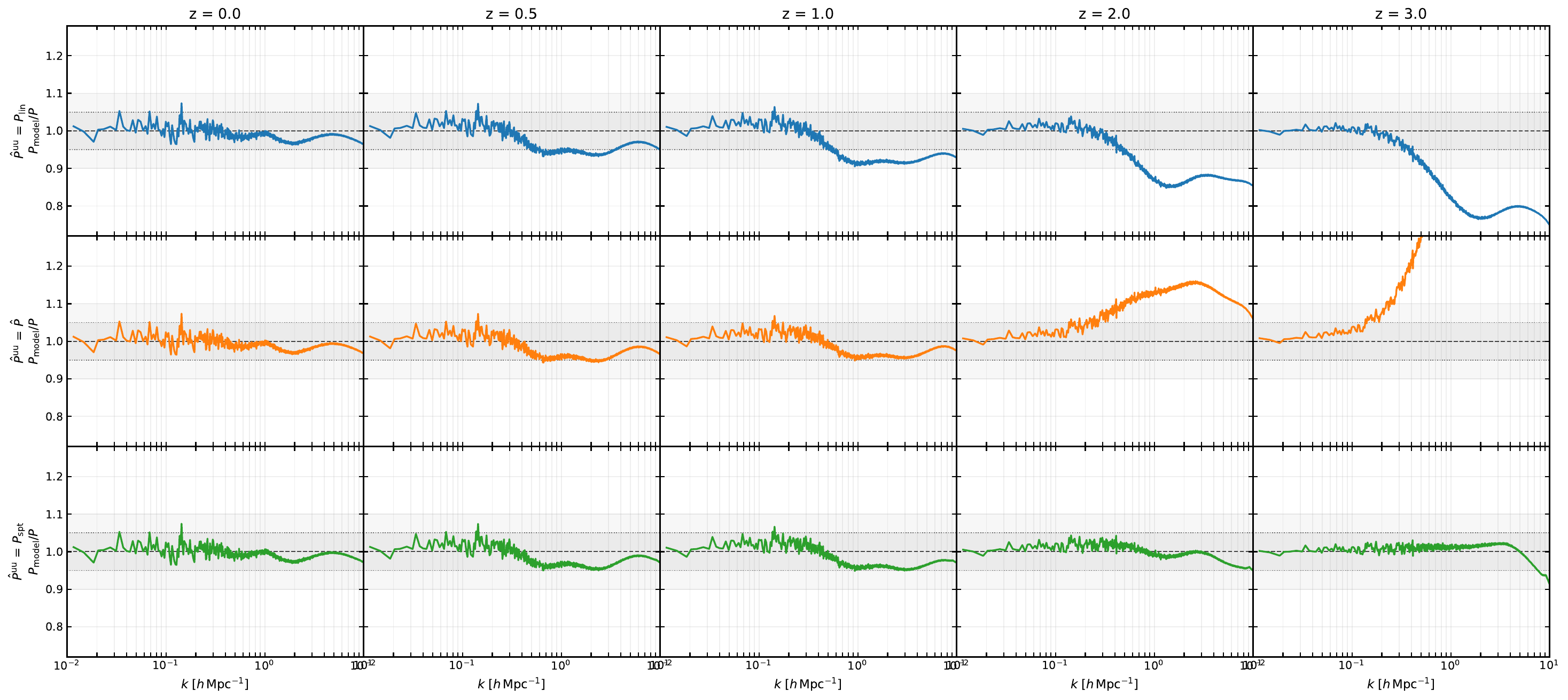}
    \caption{Ratios of the predicted matter power spectrum to the simulation measurement for the Planck 2018 cosmology. Different rows show the three prescriptions for $\hat{P}^{\rm uu}(k)$, while different columns correspond to the redshifts indicated.}
    \label{fig:Puu_test}
\end{figure*}

We similarly compare the three prescriptions for $\hat{P}^{\rm uu}(k)$ through their predictions for $P_{\rm mm}$, as shown in Figure~\ref{fig:Puu_test}. The $P_{\rm SPT}(k)$ prescription provides the best agreement at all redshifts tested and is therefore adopted.

\end{appendix}

\bibliographystyle{scpma}
\bibliography{sample701}{}

\end{multicols}
\end{document}